\documentclass[twoside,comsoc]{IEEEtran}

\usepackage{amsmath,amssymb,amsfonts,textgreek}
\usepackage{amsthm}
\usepackage{mathtools}
\usepackage{graphicx}
\usepackage{xcolor}
\usepackage{accents}
\usepackage{booktabs}
\usepackage[hidelinks]{hyperref}
\usepackage{xspace}

\usepackage[ruled,vlined,linesnumbered]{algorithm2e}
\usepackage{algpseudocode}

\usepackage{tikz}
\usetikzlibrary{automata, positioning, arrows}

\usepackage{subfigure}
    
\newcommand{\intd}[1]{\;\mathrm{d}{#1}}

\newtheorem{theorem}{Theorem}
\newtheorem{lemma}{Lemma}

\usepackage[nameinlink]{cleveref}
\crefname{figure}{Fig.}{Figs.}
\crefname{table}{Table}{Tables}
\crefname{lemma}{Lemma}{Lemmas}
\crefname{theorem}{Theorem}{Theorems}
\crefname{algorithm}{Algorithm}{Algorithms}
\crefname{appendix}{Appendix}{Appendices}
\crefname{section}{Section}{Sections}
\crefformat{section}{Section~#2#1#3}

\DeclareMathOperator{\dom}{dom}

\usepackage[absolute]{textpos}\usepackage{atbegshi}\AtBeginShipout{\begin{textblock*}{.99\paperwidth}[.5,1.5](.5\paperwidth,\paperheight)\sffamily\scriptsize\noindent\textcopyright~\the\year{} IEEE. Personal use of this material is permitted. Permission from IEEE must be obtained for all other uses, in any current or future media, including reprinting/republishing this material for advertising or promotional purposes, creating new collective works, for resale or redistribution to servers or lists, or reuse of any copyrighted component of this work in other works.\end{textblock*}}

\newcommand{\etal}{\MakeLowercase{\textit{et al.}}\xspace}


\title{Achieving Optimal Age of Information in Discontinuous Reception Devices}

\author{Hung-Chun~Lin,
        Kuang-Hsun~Lin,~\IEEEmembership{Member,~IEEE,}
        and~Hung-Yu~Wei,~\IEEEmembership{Fellow,~IEEE}\thanks{This work was supported by Qualcomm Technologies, Inc. under grant NAT-435534 and the National Science and Technology Council (NSTC), Taiwan, under Grant 113-2811-E-002-055-. \emph{(Corresponding author: Hung-Yu~Wei)}}
\thanks{This paper was partly presented at the 2023 IEEE International Conference on Communications (ICC).}
\thanks{Hung-Chun~Lin is with the School of Electrical and Computer Engineering, Georgia Institute of Technology, Atlanta, GA 30332 USA.}
\thanks{Kuang-Hsun~Lin is with the Graduate Institute of Communication Engineering, National Taiwan University, Taiwan, 106319.}
\thanks{Hung-Yu~Wei is with the Graduate Institute of Communication Engineering and Department of Electrical Engineering, National Taiwan University, Taiwan, 106319.  (e-mail: \href{mailto:hywei@ntu.edu.tw}{hywei@ntu.edu.tw})}
}

\begin{document}

\maketitle

\begin{abstract}
The variety of low latency applications in 6G makes the issue of maintaining data freshness increasingly important. However, due to battery life limitations, User Equipment (UE) should also apply power-saving procedures, such as Discontinuous Reception (DRX), which may result in additional latency. Therefore, this paper aims to study the relationship between data freshness and power-saving performance. To capture the information freshness, we use Age of Information (AoI) as the performance metric. {To the best of our knowledge, unlike previous studies that primarily focus on the trade-off between power saving and delay, this is the first study to consider the impact of DRX on the Age of Information (AoI). We have derived the closed-form solutions for both the peak-average AoI (PAoI) and time-average AoI (TAoI) under the DRX mechanism, along with their respective parameter adjustment strategies. Based on our simulation validation, these proposed strategies enable the UE to maintain the average AoI close to the theoretical lower bound while simultaneously achieving high power-saving efficiency. This positions our approach at the forefront of balancing information freshness and energy conservation in mobile and IoT networks.}
\end{abstract}

\begin{IEEEkeywords}
Age of Information (AoI),
discontinuous reception (DRX),
power-saving,
reliability
\end{IEEEkeywords}

\section{Introduction}
\IEEEPARstart{C}{onserving} energy in User Equipment (UE) is a critical challenge in wireless networks. With the emergence of next-generation networks that support a broad spectrum of services, the demand for power in these devices is increasing. Moreover, there has been a noticeable rise in the need for timely data updates. For example, in smart city systems, Internet of Things (IoT) devices are deployed extensively across various urban infrastructures, from traffic management systems to environmental monitoring sensors. These devices must operate autonomously for extended periods without the feasibility of frequent battery replacements or recharging, necessitating the efficient use of power \cite{kirimtat2020smartcitysurvey}. Concurrently, the data they collect and transmit must be of the highest freshness to inform real-time decision-making processes, such as adjusting traffic signals to optimize flow or issuing health alerts based on air quality measurements. Therefore, minimizing the power usage of UEs while ensuring the timely delivery of information will be crucial for future networks.

Discontinuous Reception (DRX) is an advanced power-saving technology pivotal in the domain of wireless communications designed to optimize the energy consumption of mobile and IoT devices while ensuring their connectivity and responsiveness. At its core, DRX allows devices to enter a low-power state if there is no downlink traffic for a while, significantly reducing energy usage by shutting down unnecessary radio frequency functions. The DRX mechanism represents a significant power-saving technology, with the 3rd Generation Partnership Project (3GPP) endorsing DRX as the primary power-saving mechanism within the 5G New Radio (NR) network architecture \cite{3gpp.38.300, 3gpp.38.321}.

While DRX allows mobile devices to significantly extend battery life by alternating between active and sleep states, this comes at the potential cost of increased latency and diminished Quality of Service (QoS) \cite{hywei2023DRXsurvey}. 
Most previous studies have discussed the trade-off between power saving and packet delay with different mathematical traffic models \cite{Koc2014DRXmodel, Fowler2012DRXdelay, hywei2016accurateDRX}. On the other hand, Chen \etal \cite{hywei2014DRXrealtraffic} monitored the DRX performance in real traffic and found that the inactivity timer exerts a lesser impact on power conservation.
The effect of DRX on real-world applications has also been a significant area of research. Wu \etal \cite{Park2021DRXIoT} utilized machine learning to dynamically adjust the DRX parameters of Machine-Type Communication (MTC) devices, enhancing energy efficiency in the IoT ecosystem without assuming traffic patterns. Moradi \etal \cite{Moradi2021DRXD2D} proposed a novel DRX model for Device-to-Device (D2D) communication by considering distinct states for data and discovery processes.
As wireless communication technologies progress, the ongoing refinement of DRX strategies for different network environments and application requirements in NR networks remains critical. The work in \cite{hywei2020DRXinmmwave, hywei2021DRXthermal} proposed an improved beam-aware DRX design for 5G millimeter wave communication and further discussed its thermal issues. Despite extensive research, literature on the impact of DRX on data freshness remains scarce.

The Age of Information (AoI) concept has gained prominence as a metric to quantify the freshness of information in a network. AoI measures the time elapsed since the generation of the last successfully received update, providing a real-time indication of data relevance \cite{Yates2021AoIsurvey}. In the context of wireless networks, where the timeliness of information can be critical for decision-making processes and autonomous operations, AoI serves as a benchmark to evaluate the efficiency of communication protocols and strategies.

In the field of AoI and energy consumption, significant progress has been made to improve the timeliness of data while efficiently managing energy resources. The approach to energy management can vary, involving energy arrival models like Energy Harvesting (EH) systems \cite{Yates2015firstEH, Bacinoglu2017unitEH, Arafa2020finiteEH, Hatami2021AoIinEH, Hossein2022EHspectrum, Zheng2019EHfrequency, AbdElmaggid2020bothEHsensing}, or directly addressing the energy costs associated with sensing or transmitting data for updates \cite{Chiang2020BSpowsaving, Moltafet2022ageconstraint, Yu2023energylimit, Gu2019TRAQ, Xu2020costfunc, Jie2022costfunc}. Since status updates are often generated by sensors, the power used for sensing may be considered in energy consumption. Furthermore, increasing transmission power can improve the Signal-to-noise ratio (SNR), potentially reducing the need for retransmissions and thereby lowering AoI. This highlights the balance between energy use and maintaining low AoI.

Research in EH aims to optimize the balance between available energy and data freshness. Initial studies like \cite{Yates2015firstEH} explored energy management in status update systems, recommending sending updates after services are complete to minimize queuing delays. Subsequent research \cite{Bacinoglu2017unitEH, Arafa2020finiteEH} examined the impact of battery size limitations. Investigations such as \cite{Hatami2021AoIinEH} focused on minimizing average AoI in IoT applications with EH sensors, utilizing cache-enabled edge nodes for timely updates. The study \cite{Hossein2022EHspectrum} introduced AI-driven methods for spectrum sharing and energy harvesting in 6G networks, showcasing the potential of deep learning techniques to minimize average AoI. The importance of optimizing update frequencies in EH IoT systems to lower penalties under unpredictable energy and information flows was highlighted in \cite{Zheng2019EHfrequency}. The study \cite{AbdElmaggid2020bothEHsensing} jointly considered the sensing and updating decisions to optimize average AoI with an EH node, taking into account both sampling and transmission costs. Generally, studies on energy arrival processes emphasize the importance of current energy storage constraints.

Moreover, other research directly correlates data freshness with energy use. Efforts to minimize energy consumption while adhering to AoI constraints include the study \cite{Chiang2020BSpowsaving}, which proposed a linear programming algorithm to reduce operation and transmission costs at base stations within AoI limitations. Moltafet \etal \cite{Moltafet2022ageconstraint} minimized transmitting power subject to an average AoI constraint in wireless sensor networks through the Lyapunov drift-plus-penalty method. In scenarios like IoT, where devices often have limited power, power consumption becomes a constraint. Yu \etal \cite{Yu2023energylimit} sought to minimize average AoI in short-packet communications under a power constraint of transmitting status updates and pilot signals, the latter for channel estimation. Gu \etal \cite{Gu2019TRAQ} employed a Truncated Automatic Repeat Request (TARQ) scheme in error-prone channels and optimizes average AoI under an average energy consumption constraint. Some studies combine AoI and energy considerations, employing a weighted sum cost function to address both aspects. For instance, the cost function in \cite{Xu2020costfunc} consists of the user's average AoI and the sensor's energy consumption. Gong \etal \cite{Jie2022costfunc} considered sensing and transmission power consumption and jointly minimized them with average AoI via a Markov Decision Process (MDP). 

Distinct from the focus of existing research on energy management at the transmitter end, our investigation into the timer-based and receiver-based energy-saving mechanism DRX in 6G fills a critical gap in the literature. {Most state-of-the-art DRX research focuses on the tradeoff between power consumption and latency, with a limited investigation into the interplay between DRX and AoI. Therefore, we aim to provide a comprehensive analysis of AoI for UEs with DRX configurations and propose optimized policies for DRX management.}

In our preliminary conference version \cite{HClin2023DRXAoIconf}, we derived a closed-form solution for the peak-average AoI (PAoI) metric and introduced a DRX service policy for reducing average AoI. This extended version advances our work by analyzing the time-average AoI (TAoI) metric's closed-form solution and proving the DRX policy's optimality for PAoI. We propose a novel service policy for TAoI and demonstrate through simulations the distinct approaches required for optimizing PAoI versus TAoI. Additionally, we discuss how delay optimization significantly diverges from average AoI, underlining the unique challenges in DRX policy design.

To the best of our knowledge, {this study represents a pioneering effort to inspect the impact of data freshness in receiver-end power-saving mechanisms}, a perspective that has been notably absent in prior research. We find that {minimizing delay does not mean average AoI can also be minimized in DRX mechanism}. Balancing these two aspects is crucial for the design of efficient wireless communication systems that are both energy-efficient and capable of delivering timely information. The contributions of this research are outlined as follows:
\begin{enumerate}
    \item To the best of our knowledge, this research represents the initial effort to analyze the AoI performance {for a UE with DRX configured}.
    \item We derive a closed-form expression for both the peak-average and time-average AoI, based on specific DRX configurations.
    \item The study explores the DRX configuration strategies to optimize both types of average AoI. {Our investigation finds that optimizing PAoI typically requires reducing DRX sleep time and meeting minimum sleep ratios, while increasing DRX sleep time or maintaining a higher ratio can benefit TAoI in some cases. These strategies may align at high arrival rates. We also highlight the distinct goals of minimizing network delay and optimizing AoI in a status update system.}
    \item {Our simulations demonstrate the effectiveness of our recommended strategies in minimizing the average AoI.}
\end{enumerate}

\section{System model}\label{sec:system_model}
\subsection{Status update system with the DRX mechanism}
This research investigates a status update system comprising a source-destination duo. The source generates status updates at a rate of $\lambda$, following a Poisson process, and interfaces with a Next Generation NodeB (gNB){, which functions as a base station in traditional cellular networks.} We assume that the gNB delivers updates to the {mobile device} (referred to as UE in this study) through a reliable {downlink transmission}, and the transmission delay is insignificant for simplicity \cite{Koc2014DRXmodel, Sharma2019DCDRX}. {Furthermore, updates are considered to be small and of fixed size, as is common in many real-time monitoring applications due to the standardized nature of the transmitted information. This consideration reinforces the negligible transmission, over-the-air, and processing delays in our model.\footnote{{While we do not explicitly model the over-the-air delay, it is important to note that any such delay would be minimal for the packet sizes considered in our system. For the sake of completeness, we can consider these minimal delays as part of the overall processing delay of the system. Specifically, if we were to include a processing delay of \( T_d \) for each packet before UE reception, it would effectively shift all packet generation times by \( T_d \) and thus maintain the Poisson arrival process. Consequently, the sleep ratio would remain unchanged, and the average AoI results would increase by \( T_d \) due to the increased timestamp. For clarity and simplicity, we omit this processing time in the following calculations, focusing on the core dynamics of our DRX model.}}} In the rest of the paper, the terms `packet' and `status update' will be used interchangeably.

\begin{figure}
    \centering
    \includegraphics[width=.85\linewidth]{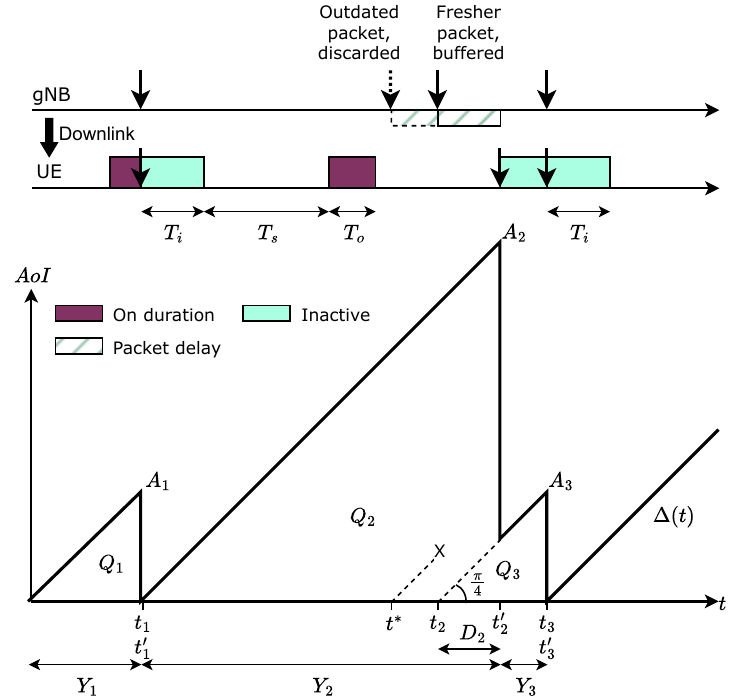}
    \caption{DRX state transition with packet arrivals, and the AoI evolution at the UE with the DRX mechanism. The arrows indicate packet arrivals.}
    \label{fig:example}
\end{figure}

The UE is configured with the DRX mechanism. According to the 3GPP standard \cite{3gpp.38.300}, the DRX mechanism can be characterized by the on-duration timer, inactivity timer, and DRX cycle. The line labeled UE in \cref{fig:example} illustrates a classic scenario of DRX operation. A UE monitors {the Physical Downlink Control Channel (PDCCH)} when the on-duration timer is running. If there is any downlink transmission before the on-duration timer expires, the UE will start its inactivity timer for a period $T_i$. Every packet arrival during the inactivity timer running will restart the inactivity timer. If there is no packet arrival before the expiry of the on-duration timer or inactivity timer, the UE will enter the dormancy period, and the UE stops decoding PDCCH for a period of $T_s$ to save power. Then, the UE starts its on-duration timer for a period $T_o$ and monitors the downlink traffic. Since the UE will monitor the PDCCH when the on-duration timer or inactivity timer is running, we call this period active. When packet arrival occurs during the dormancy period, due to the assumption that there is no transmission time between a gNB and a UE, the UE receives the packet upon the dormancy period ends and starts its inactivity timer immediately. The gNB is able to accurately deliver the packet exactly when the UE awakens due to its possession of the UE's DRX parameters.

Costa \etal \cite{Costa2016peakAge} have verified discarding outdated packets waiting in the queue can significantly improve the AoI performance. Bedewy \etal \cite{Bedewy2019LGFS} have also proved a Last-Generated, First-Served (LGFS) scheduling policy can be age-optimal under a constant service time. The policy prioritizes the processing of the most recently generated packets, thereby ensuring the newest information is served first. During the dormancy period, the system is equivalent to the case that the UE is serving a null packet for a constant time $T_s$, and all the upcoming packets will be stored in the buffer. Following the prior research, we propose that the UE should also adopt the LGFS policy for packet management. As a result, when a UE receives buffered packets at the end of the dormancy period, only the freshest packets from past arrivals will be received, and the early generated status update can be discarded if more than one status updates arrive during the same dormancy period.

\begin{figure}
    \centering
    \resizebox{45ex}{18ex}{
    \begin{tikzpicture}[->,>=stealth', shorten >=1pt, auto,
    node distance=4cm, scale=0.6, 
    transform shape, align=center, line width=0.6pt,
    state/.style={circle, draw, minimum size=2cm}]
    \node[state, ] (S1) {On \\$S_1$};
    \node[state, right of=S1,] (S2) {Inactive \\$S_2$};
    \node[state, right of=S2,] (S3) {DRX sleep \\$S_3$};
    
    \draw (S1) edge[red, dashed, bend left=9ex, above, auto] node{$P_{13}$} (S3)
    (S1) edge[blue, bend left, above, auto] node{$P_{12}$} (S2)
    (S2) edge[blue, loop, in=180,out=220,looseness=5] node{$P_{22}$} (S2)
    (S3) edge[blue, bend left, above, swap] node{$P_{32}$} (S2)
    (S2) edge[red, dashed, bend left, below, swap] node{$P_{23}$} (S3)
    (S3) edge[red, dashed, bend left=9ex, below, auto] node{$P_{31}$} (S1);
    \end{tikzpicture}
    }
    \caption{DRX state transition diagram. The blue lines mean the transition with packet arrival, and the red dashed lines represent the transition with no packet arrival.}
    \label{fig:state_transition_diagram}
\end{figure}
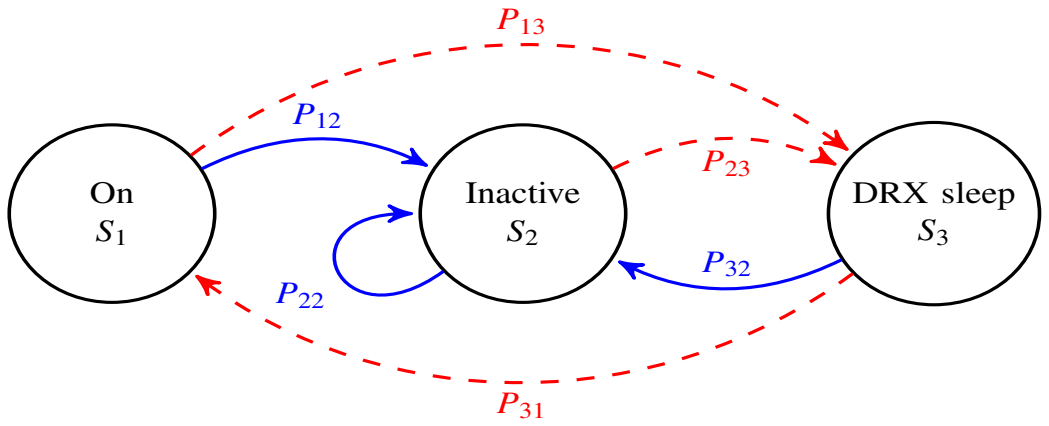

\subsection{DRX states transition}
We model the DRX mechanism in the status update system through a semi-Markov process, encompassing the states of On, Inactive, and DRX Sleep. The transitions between these states are illustrated in the state transition diagram \cref{fig:state_transition_diagram}, with the probability of moving from state \(S_i\) to \(S_j\) represented as \(P_{ij}\). The roles of these states are defined as follows:

\begin{enumerate}
    \item \textbf{On (\(S_1\))}: This state is active when the UE's on-duration timer is running, while its inactivity timer is not. Upon entering the On state, the UE monitors the PDCCH. If no packet arrives during the duration \(T_o\), the UE transitions into the DRX Sleep state (\(S_3\)). Conversely, if a packet is received, the UE immediately shifts to the Inactive state (\(S_2\)).
    
    \item \textbf{Inactive (\(S_2\))}: The UE stays in this state while the inactive timer is activated, regardless of the status of the on-duration timer. During the inactive state, the UE activates its RF module and continues to monitor the PDCCH for an interval of \(T_i\). The arrival of a packet during this time resets the inactivity timer, starting another monitoring period of \(T_i\) for the PDCCH. Absence of packet arrival triggers a move to \(S_3\).
    
    \item \textbf{DRX Sleep (\(S_3\))}: This state indicates a dormancy period for the UE, during which it deactivates its RF module to conserve energy over a set period \(T_s\). Given the gNB's awareness of the UE's DRX configuration, packets arriving during this period can be forwarded to the UE immediately following the end of the DRX Sleep. This results in the UE moving back to \(S_2\) in case of packet reception, or reverting to \(S_1\) if not.
\end{enumerate}

{To sum up, in active states such as On and Inactive, the UE transitions to the Inactive state and resets the timers upon receiving a packet. If no packets arrive within the durations of \(T_o\) or \(T_i\), the UE transitions to the DRX sleep state. During the DRX sleep state, the \(T_s\) timer counts down fully regardless of new packet arrivals, and the UE transitions to different states based on packet arrivals during the sleep period.}

The gNB is tasked with setting the parameters for the on-duration timer (\(T_o\)), inactivity timer (\(T_i\)), and sleep duration (\(T_s\)) for the UE. {While these timers are predefined and introduce a periodic element to the DRX mechanism, packet arrivals influence the UE's transitions between states, and the timing of UE transitions depends on its current state (active or DRX sleep). This flexibility allows the DRX mechanism to adapt to varying traffic conditions while still maintaining predictable energy savings.} It is also critical to establish a minimum threshold for the sleep duration (\(T_{s}^{\min}\)) to guarantee that the transitions between the UE's states are realistically paced, avoiding overly frequent switching \cite{3gpp.38.331}.

\section{Characterizing Age of Information in Discontinuous Reception devices}\label{sec:AoI_in_DRX}

After clarifying the DRX operation, we observe the age process under the influence of DRX. Then, we define the metrics that can be used to evaluate the average age performance, namely the peak-average AoI and time-average AoI.

\subsection{Age process with the DRX mechanism}

\cref{fig:example} illustrates the progression of AoI with the DRX mechanism. The sequence of packet generation at the source\footnote{Both $t_0$ and $t'_0$ are considered to be $0$.} is denoted by times $t_1, t_2, \cdots$, with packet reception instances at the UE marked by $t'_1, t'_2, \cdots$, and discarded packets are generated at times $t^*, \cdots$. We define $N(t)$ as the index of most recently received packets
\begin{equation}\label{eq: N_index_definition}
    N(\tau) \triangleq \max\{n|t'_n \le \tau\}.
\end{equation}
and $u(\tau)$ as the timestamp of the arrival at the gNB of the most recently received packet by the UE at time $\tau$, determined by 
\begin{equation}
    u(\tau) \triangleq t_{N(\tau)} = \max\{t_n|t'_n \le \tau\}.
\end{equation}

The age process $\Delta(t)$ at the UE is then defined as
\begin{equation}\label{eq:definition_of_TAoI}
\Delta(t) = t - u(t).
\end{equation}

If a packet reaches the gNB while the UE is active, then $t_i = t'_i$, resulting in the AoI dropping to zero at $t'_i$. This scenario is depicted for $t'_1$ and $t'_3$ in \cref{fig:example}. {Packets that arrive during a UE's dormancy period are discarded and not indexed if a more recent packet arrives within that period. The last packet received during the dormancy period is delivered at the end of the period, marked as \( t'_i \). At \( t'_i \), the AoI resets to \( t'_i - t_i \), as observed at \( t'_2 \).}
We identify with $D_k$ the delay of the packet $k$, defined as 
$$
D_k = t'_k - t_k,
$$ 
and the interval between the reception of $(k-1)$th packet and the $k$th packet, labeled as $Y_k$, can be obatined by 
$$Y_k = t'_k - t'_{k-1}.$$

The age value reached just before the $k$th update reception is known as the peak age \cite{Costa2016peakAge}, defined as
\begin{equation}\label{eq: peak_age_definition}
A_k = D_{k-1} + Y_k,  
\end{equation}
which {consists of the age just after the \( (k-1) \)th update reception, \( D_{k-1} \), and the the increasing age during the time from \( t'_{k-1} \) to \( t'_k \). Since the age function \(\Delta(t)\) increases linearly with a slope of one, \( A_k \) is the sum of \( D_{k-1} \) and the time interval from \( t'_{k-1} \) to \( t'_k \), \( Y_k \). The peak age \( A_k \)} can be viewed as the maximum value of the AoI before packet receptions, providing information on the worst-case age.  This study uses AoI and age interchangeably, referencing the process $\Delta(t)$.

\subsection{Overview of average AoI calculation}

Assuming ergodicity of the age process $\Delta(t)$, the formula of the time-average AoI\ $\Delta_T$ is defined as
\begin{equation}\label{eq:TAoI_integral}
    \Delta_T = \lim_{\tau\to\infty}\frac{1}{\tau}\int_{0}^{\tau}\Delta(t)\intd{t},
\end{equation}
which is the time average of $\Delta(t)$ under the interval of $(0,\tau)$ as $\tau$ goes to infinity. However, due to the sawtooth curve property, the integration of the age function is complicated. Instead of integrating directly, Costa \etal \cite{Costa2016peakAge} have proposed to calculate the expected value of the trapezoidal or triangle area $Q_k$ below the AoI function via $Y_k$ and $D_{k-1}$ to get TAoI, where we have 
\begin{equation}
    \mathbb{E}[Q_k] = \frac{1}{2}\mathbb{E}[Y_k^2]+\mathbb{E}[Y_k D_{k-1}].
\end{equation}

For $\mathbb{E}[Y_k D_{k-1}]$, since $Y_k$ starts from $t'_{k-1}$, and each $t'_k$ is always followed by the start of an inactive period, $Y_k$ and $D_{k-1}$ are independent. Moreover, all $Y_k$ and $D_{k-1}$ are identically distributed for $k$. Therefore, we can drop the subscript and write $\mathbb{E}[Y_k D_{k-1}] = \mathbb{E}[Y] \mathbb{E}[D]$. In addition, the ergodicity of the age process also implies $\mathbb{E}[Y] = \lim_{\tau\to\infty}\frac{\tau}{N(\tau)}$.

Since we do not count the discarded updates, we introduce the effective arrival rate $\lambda_e$, defined as 
\begin{equation}
\lambda_e\triangleq \lim_{\tau\to\infty}\frac{N(\tau)}{\tau} = \frac{1}{\mathbb{E}[Y]},
\end{equation} 
to represent the effective rate of received packets, with $N(\tau)$ representing the count of packets successfully received by time $\tau$ in \eqref{eq: N_index_definition}. Following this, we can express the TAoI $\Delta_T$ as
\begin{equation}\label{eq:TAoI_formula}
    \Delta_T = \lambda_e \mathbb{E}[Q_k] = \frac{\lambda_e}{2}\mathbb{E}[Y^2]+\mathbb{E}[D].
\end{equation}

In addition to the calculation of TAoI, Costa \etal have proposed another useful metric for evaluating average AoI in \cite{Costa2016peakAge}, called peak-average AoI. PAoI represents the average of the worst-case AoI and can be calculated by averaging the peak values of the sawtooth curve defined in \eqref{eq: peak_age_definition}. The formula of PAoI $\Delta_P$ can be defined as
\begin{equation}\label{eq:PAoI_formula}
    \Delta_P = \mathbb{E}[A_k] = \mathbb{E}[D] + \mathbb{E}[Y] = \mathbb{E}[D] + \frac{1}{\lambda_e}.
\end{equation}

In conclusion, we have to obtain $\lambda_e$ and $\mathbb{E}[D]$ to get the PAoI. If we further calculate the second moment of the inter-reception time $\mathbb{E}[Y^2]$, the TAoI can be determined. We will get these three terms in the following discussion.

\section{Sleep ratio and Average age with DRX mechanism}\label{sec:mathematics}
We use the sleep ratio, the percentage of time a UE stays in DRX sleep, as the metric for power saving. For the information freshness, we give the closed-form solution of two types of average AoI to assess the overall performance of AoI.
\subsection{Sleep ratio \texorpdfstring{$\gamma$}{\textgamma}}
We initially determine the system's sleep ratio through the subsequent analysis. As indicated by the state transition diagram \cref{fig:state_transition_diagram}, the state transition probabilities for the semi-Markov process are deduced. When the UE is in the On state \(S_1\), it transitions to the Inactive state \(S_2\) if a packet arrives within the on-duration timer \(T_o\). {Since the packet arrival process is a Poisson process, the inter-arrival time of two packets follows an exponential distribution with rate $\lambda$. The transition probability $P_{12}$ is thus the probability that the next packet arrives within time $T_o$, where 
\begin{equation}
     P_{12} = \Pr(t<T_o) = \int_0^{T_o} \lambda e^{-\lambda t}\intd{t} = 1-e^{-\lambda T_o}.
\end{equation}}

Otherwise, the UE transitions to the DRX sleep state \(S_3\). {The state transition probabilities \(P_{13}\) can be written as
\begin{equation}
   P_{13} = 1 - P_{12} = e^{-\lambda T_o}.
\end{equation}}

$P_{22}$, $P_{23}$, $P_{31}$ and $P_{13}$ can be calculated similarly. Therefore, we can write the state transition probability matrix as 
\begin{equation}
    P = \begin{bmatrix}
P_{11} & P_{12} & P_{13}\\
P_{21} & P_{22} & P_{23}\\
P_{31} & P_{32} & P_{33}
\end{bmatrix} = 
\begin{bmatrix}
0 & 1-e^{-\lambda T_o} & e^{-\lambda T_o}\\
0 & 1-e^{-\lambda T_i} & e^{-\lambda T_i}\\
e^{-\lambda T_s} & 1-e^{-\lambda T_s} & 0
\end{bmatrix}.
\end{equation}

Then, we denote $\pi_i$ as the steady-state probability of state $S_i,\forall i \in \{1,2,3\}$. {The steady-state probabilities represent the relative frequency of entering each state.} By applying the balance equations, where $\pi_i = \sum_{j=1}^{3}\pi_j P_{ji}$ and $\sum_{i=1}^3 \pi_i = 1$, we can write the steady-state probabilities as 
\begin{equation}
    \pi_1 = \frac{P_{23}P_{31}}{\Bar{P}},\ \  \pi_2 = \frac{1-P_{13}P_{31}}{\Bar{P}}, \ \ \pi_3 = \frac{P_{23}}{\Bar{P}},
\end{equation}
where $\Bar{P} = 1-P_{13}P_{31}+P_{23}P_{31}+P_{23}$. {These probabilities sum to one and reflect how the system distributes its presence across different states over time, while they do not account for the actual time spent in each state. As a result, we will discuss} the expected sojourn time in each state. For state $S_1$ and $S_2$, the UE will change the state immediately when a packet arrives. In contrast, the UE in $S_3$ will have a fixed sleep time $T_s$, and the state transition occurs after the UE wakes up. We denote the random variables of the sojourn time in state $S_i$ as $W_i,\forall i \in \{1,2,3\}$. For $W_1$, we can calculated $\mathbb{E}[W_1]$ as
\begin{equation}
    \mathbb{E}[W_1] = \int_0^{T_o} \tau \lambda e^{-\lambda \tau} \intd{\tau} + \int_{T_o}^{\infty} T_o \lambda e^{-\lambda \tau} \intd{\tau} = \frac{1-e^{-\lambda T_o}}{\lambda}.
\end{equation}

$\mathbb{E}[W_2]$ can be derived in a similar way. Thus, the expected values of $W_2$ and $W_3$ are:
\begin{equation}
    \mathbb{E}[W_2] = \frac{1-e^{-\lambda T_i}}{\lambda},\ \ \mathbb{E}[W_3] = T_s.
\end{equation}

Finally, we define the equilibrium probability $\rho_i$ in state $S_i$ \cite{ross1996stochastic} as
\begin{equation}\label{eq:equilibrium probability}
    \rho_i = \frac{\pi_i\mathbb{E}[W_i]}{\sum_{j=1}^3\pi_j\mathbb{E}[W_j]},
\end{equation}
{which is the steady-state probability weighted by the expected sojourn time in state $i$. It provides a more comprehensive view of the system by considering both the frequency of visits to each state and the duration of stay in each state. It practically means the long-run proportion of time that the UE stays in state $i$.}

The sleep ratio $\gamma$ is the {long-run proportion of time that the UE stays in DRX sleep, which is exactly the} equilibrium probability in $S_3$ of the semi-Markov process. Thus, we can compute $\gamma$ as
\begin{equation}\label{eq:sleep_ratio}
\begin{aligned}
\gamma &= \rho_3 = \frac{\pi_3\mathbb{E}[W_3]}{\sum_{i=1}^3\pi_i\mathbb{E}[W_i]} \\
    &= \frac{\lambda T_s}{(\lambda T_s + e^{-\lambda T_s} - 1) + e^{\lambda T_i} (1 - e^{-\lambda (T_s+T_o)})}.
\end{aligned}
\end{equation}

\subsection{Effective arrival rate \texorpdfstring{$\lambda_e$}{\textlambda\_e}}\label{subsec:effective_arrival_rate}
The effective arrival rate $\lambda_e$ is the arrival rate only considering the received packets, instead of all packets coming to the gNB. The event $\varphi_i$ denotes that a packet arrives in state \(i\). Since the packet arrivals follow the Poisson process, we have the probability \(\Pr(\varphi_i) = \rho_i\), where $\rho_i$ is the equilibrium probability of state $i$. Utilizing the law of total probability, we can express \(\lambda_e\) as follows:
\begin{equation}
    \lambda_e = \lambda \Pr(\Phi) = \lambda(\sum_{i=1}^3 \Pr(\Phi|\varphi_i) \rho_i),
\end{equation}
where \(\Phi\) is the event of a packet being successfully received.

If a packet arrives when the UE is in the states On and Inactive, the UE will process the packet immediately, so the reception of the packet is guaranteed, and thus we have $\Pr(\Phi|\varphi_1) = \Pr(\Phi|\varphi_2) = 1$.

However, only the latest packet in the DRX sleep state will be received. Considering such states have a fixed duration time of $T$. For a packet arriving when the state has begun for $\tau$ units of time, it can be received only when there is no packet coming during the remaining $T - \tau$ units of time. Following the assumption of Poisson arrivals, the corresponding probability is $e^{-\lambda(T-\tau)}$. The probability that a packet arrives at time $\tau$ is $\frac{1}{T}$. Therefore, after replacing $T$ with $T_s$, the duration time of the state DRX sleep, we obtain the probability that a packet is received during the DRX state as

\begin{equation}\label{eq: prob_rec_pkt_in_state_3}
\begin{aligned}
    \Pr(\Phi|\varphi_3) &= \int_0^{T_s} e^{-\lambda(T_s-\tau)} \frac{1}{T_s} \;\mathrm{d}\tau=\frac{1-e^{-\lambda T_s}}{\lambda T_s}.
\end{aligned}
\end{equation}

By integrating these insights and using $\rho_3 = \gamma$ , we can express the effective arrival rate \(\lambda_e\) as:
\begin{equation}\label{eq:lambda_e_result}
    \lambda_e = \lambda\left(1 + \gamma \left(\frac{1-e^{-\lambda T_s}}{\lambda T_s} - 1\right) \right).
\end{equation}

\subsection{Expected delay \texorpdfstring{$\mathbb{E}[D]$}{E[D\_(k-1)]} and PAoI}
The delay represents the time that a received packet stays at the gNB. It's important to note that our analysis only includes packets that are successfully received; hence, delays from abandoned packets are not considered. This approach narrows our sample space to solely \textit{received} packets. We define \(\phi_i\) as the event of a received packet arriving during state \(i\). The events \(\phi_1, \phi_2, \phi_3\) partition this new sample space, with their probabilities expressed as \(\Pr(\phi_i) = \Pr(\varphi_i \cap \Phi)/\Pr(\Phi)\).

The delay is computed by conditioning on the states of successfully received packet arrivals. In states On and Inactive, the gNB transmits the packet to the UE immediately, resulting in zero delay:
\begin{equation}
    \mathbb{E}[D|\phi_1] = \mathbb{E}[D|\phi_2] = 0.
\end{equation}

Conversely, if a packet is successfully received during the DRX sleep state, the expected delay is calculated similarly to our previous approach (as in \eqref{eq: prob_rec_pkt_in_state_3}), weighted by the remaining time \(T_s-\tau\):
\begin{equation}\label{eq: expected_rec_pkt_delay_in_state_3}
\begin{aligned}
     \mathbb{E}[D|\phi_3] &= \frac{\int_0^{T_s} (T_s-\tau) e^{-\lambda(T_s-\tau)} \frac{1}{T_s} \;\mathrm{d}\tau}{\Pr(\Phi|\varphi_3)}\\
     &= \frac{1}{\lambda \Pr(\Phi|\varphi_3)}\left(\frac{1-e^{-\lambda T_s}}{\lambda T_s} - e^{-\lambda T_s}\right).
\end{aligned}
\end{equation}

Applying the law of total expectation gives us:
\begin{align}
        \mathbb{E}[D] &= \sum_{i=1}^{3} \mathbb{E}[D|\phi_i] \frac{\Pr(\Phi|\varphi_i) \rho_i}{\Pr(\Phi)}\nonumber\\
        &=\frac{\rho_3 \left(\frac{1-e^{-\lambda T_s}}{\lambda T_s} - e^{-\lambda T_s}\right)}{\lambda \Pr(\Phi)}.\label{eq:delay_result_original_form}\\
        &=\frac{1}{\lambda}\left(\frac{1 - e^{-\lambda T_s}-\lambda T_s e^{-\lambda T_s}}{e^{\lambda T_i}(1 - e^{-\lambda (T_o + T_s)})}\right).\label{eq:delay_result_simplified}
\end{align}

Combining the results for the effective arrival rate in \eqref{eq:lambda_e_result} with the expected delay in \eqref{eq:delay_result_original_form}, we derive the closed-form solution of the PAoI:
\begin{align}
    \Delta_P &= \mathbb{E}[D] + \frac{1}{\lambda_e}\nonumber\\
    &= \frac{1}{\lambda}\frac{1 + \gamma \left( \frac{1-e^{-\lambda T_s}}{\lambda T_s} - e^{-\lambda T_s} \right)}{1 + \gamma \left( \frac{1-e^{-\lambda T_s}}{\lambda T_s} - 1 \right)}\label{eq:PAoI_result}\\
    &=\frac{1}{\lambda}\left(1 + \frac{\lambda T_s ( 1 - e^{-\lambda T_s})}{e^{\lambda T_i}(1 - e^{-\lambda (T_o + T_s)})}\right).\label{eq:PAoI_result_simplified}
\end{align}

\subsection{The second moment \texorpdfstring{$\mathbb{E}[Y^2]$}{E[Y\_k\^~2]} and TAoI}\label{sec: Y_square_and_TAoI}
\begin{figure}
    \centering
    \includegraphics[width=\linewidth]{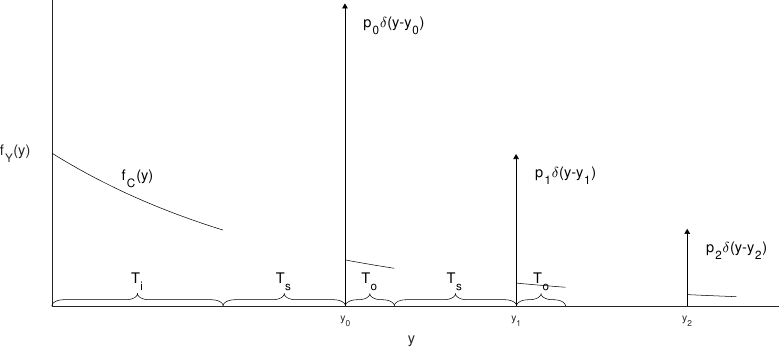}
    \caption{The probability density function of the inter-reception time $Y$. The vertical lines with arrows are Dirac delta functions.}
    \label{fig:pdf_of_y}
\end{figure}

Before addressing $\mathbb{E}[Y^2]$, we outline $Y$'s characteristics, representing the time between two successful receptions. {After a reception, the UE transitions to an inactive state and enters sleep mode after \( T_i \) if no packets arrive. It then alternates between the On state and DRX sleep mode if there are still no packet arrivals.} To depict $Y$'s probability density function (pdf), we correlate the time axis with the sequential occurrence of the Inactive state, DRX sleep, and On state. It's crucial to recognize that packets arriving during the Inactive and On states are processed instantly, whereas those arriving during DRX sleep await processing until the UE's next active phase, potentially prolonging reception time. As illustrated in \cref{fig:pdf_of_y}, $Y$ is a mixed random variable with its continuous segment modeled by an exponential distribution with mean $\lambda$. Conversely, the discontinuous segment reflects periods where no receptions happen, specifically during DRX sleep, with probabilities at each DRX sleep's conclusion indicating the likelihood of packet arrivals within these intervals. Hence, the pdf of $Y$, $f_Y(y)$, is expressed as follows:
\begin{equation}
    f_Y(y)=\sum_{n=0}^\infty p_n \delta(y - y_n) + f_C(y),
\end{equation}
where the $\delta(y)$ is Dirac delta function. The points where the delta functions will appear are $y_n$, and the corresponding probabilities are $p_n$. On the other hand, $f_C(y)$ is the continuous part of $Y$. We can write their expressions as 
\begin{align}
    y_n &= T_i + T_s + n(T_o + T_s);\label{eq:def_of_yn}\\
    p_n &= P[y=y_n] = \int_{y_n - T_s}^{y_n} \lambda e^{-\lambda t} \;\mathrm{d}t = e^{-\lambda (y_n - T_s)} - e^{-\lambda y_n};\label{eq:def_of_pn}\\
        f_C&(y) = \begin{cases}
        \lambda e^{-\lambda y}&, y\in\{ [0,T_i] \cup (y_n,y_n+T_o],\ \forall n\ge 0 \}\\
        0.&,\text{otherwise.}
    \end{cases}
\end{align}

By clearly defining the pdf of $Y$, we can obtain the formula for the expected value of $Y^2$ as follows:

\begin{align}\label{eq:prelimary_expected_value_of_y_square}
    \mathbb{E}&[Y^2] = \int_0^\infty y^2 \left( \sum_{n=0}^\infty p_n \delta(y - y_n) + f_C(y)\right)\;\mathrm{d}y \nonumber \\
    &= \sum_{n=0}^\infty p_n y_n^2 + \int_0^{T_i} y^2 \lambda e^{-\lambda y} \;\mathrm{d}y + \sum_{n=0}^{\infty} \int_{y_n}^{y_n+T_o} y^2 \lambda e^{-\lambda y} \;\mathrm{d}y \nonumber \\
    &= \sum_{n=0}^\infty \left( y_n^2 (e^{-\lambda (y_n - T_s)} - e^{-\lambda y_n}) + \frac{e^{-\lambda y_n}}{\lambda^2} \left( (y_n \lambda + 1)^2 + 1 \right) \right. \nonumber \\
    &- \left. \frac{e^{-\lambda (y_n + T_o)}}{\lambda^2} \Bigl(\bigl((y_n + T_o) \lambda + 1\bigr)^2 + 1\Bigr) \right) \nonumber \\
    &+\frac{1}{\lambda^2}\left(2-\bigl((T_i \lambda + 1)^2 + 1\bigr)e^{-\lambda T_i}\right).
\end{align}

However, if we want to obtain the analytical solution for  \eqref{eq:prelimary_expected_value_of_y_square}, the remaining part to be addressed is the summation. After expanding $y_n$ and simplifying \eqref{eq:prelimary_expected_value_of_y_square}, we find that there are only the following two types of remaining terms:
\begin{align}
f(A,B) &= \sum_{n=0}^\infty e^{-(A+Bn)\lambda} = \frac{e^{-A\lambda}}{1-e^{-B\lambda}};\label{eq:formula_f(A,B)}\\
g(A,B) &=\sum_{n=0}^\infty (A+Bn)e^{-(A+Bn)\lambda} = \frac{Ae^{-A\lambda}}{1-e^{-B\lambda}} + \frac{Be^{-(A+B)\lambda}}{(1-e^{-B\lambda})^2} \nonumber\\
&= \frac{Ae^{-A\lambda} + (B-A)e^{-(A+B)\lambda}}{(1-e^{-B\lambda})^2},\label{eq:formula_g(A,B)}
\end{align}
where A and B are any real numbers greater than 0. Both \eqref{eq:formula_f(A,B)} and \eqref{eq:formula_g(A,B)} can be derived using the formula of geometric series. Afterward, by replacing all terms containing $n$ with the above two equations, we can obtain the final analytical solution of $\mathbb{E}[Y^2]$ as follows:
\begin{align}\label{eq:expected_value_of_y_square_result}
    \mathbb{E}&[Y^2] = \frac{2}{\lambda}[g(T_i+T_s, T_s+T_o)-g(T_i+T_s+T_o, T_s+T_o)] \nonumber \\
    &+ \frac{2}{\lambda^2}[f(T_i+T_s, T_s+T_o)-f(T_i+T_s+T_o, T_s+T_o)]\nonumber \\
    &+ 2 T_s g(T_i+T_s+T_o, T_s+T_o) + T_s^2 f(T_i+T_s+T_o, T_s+T_o) \nonumber \\
    &+ \frac{1}{\lambda^2}(2-((T_i \lambda + 1)^2 + 1)e^{-\lambda T_i}) + e^{-\lambda T_i}(T_i+T_s)^2.
\end{align}

Finally, we conclude that the closed-form solution of TAoI, as given in \eqref{eq:TAoI_formula}, follows the results of the effective arrival rate $\lambda_e$ \eqref{eq:lambda_e_result}, expected delay $\mathbb{E}[D]$ in \eqref{eq:delay_result_simplified}, and the $\mathbb{E}[Y^2]$ in \eqref{eq:expected_value_of_y_square_result} derived in this subsection. It can be written as:

\begin{align}\label{eq:closed_form_DeltaT}
\Delta_T &= \frac{\lambda_e}{2}\mathbb{E}[Y^2]+\mathbb{E}[D] = \frac{\lambda}{2}\biggl(1 + \gamma\Bigl(\frac{1-e^{-\lambda T_s}}{\lambda T_s}-1\Bigr)\biggr) \nonumber\\
&\times \Biggl(\frac{2}{\lambda}\biggl(\Bigl(\frac{(T_i+T_s)e^{-\lambda(T_i+T_s)} + (T_s+T_o-T_i)e^{-\lambda(T_i+2T_s+T_o)}}{\bigl(1-e^{-\lambda(T_s+T_o)}\bigr)^2}\Bigr)\nonumber\\
&- \Bigl(\frac{(T_i+T_s+T_o)e^{-\lambda(T_i+T_s+T_o)} - T_i e^{-\lambda(T_i+2T_s+2T_o)}}{\bigl(1-e^{-\lambda(T_s+T_o)}\bigr)^2}\Bigr)\biggr) \nonumber\\
&+ \frac{2}{\lambda^2}\biggl(\Bigl(\frac{e^{-\lambda(T_i+T_s)}}{1-e^{-\lambda(T_s+T_o)}}\Bigr) - \Bigl(\frac{e^{-\lambda(T_i+T_s+T_o)}}{1-e^{-\lambda(T_s+T_o)}}\Bigr)\biggr) \nonumber\\
&+ 2 T_s \biggl(\frac{(T_i+T_s+T_o)e^{-\lambda(T_i+T_s+T_o)} - T_i e^{-\lambda(T_i+2T_s+2T_o)}}{\bigl(1-e^{-\lambda(T_s+T_o)}\bigr)^2}\biggr) \nonumber\\
&+ T_s^2 \biggl(\frac{e^{-\lambda(T_i+T_s+T_o)}}{1-e^{-\lambda(T_s+T_o)}}\biggr) + \frac{1}{\lambda^2}\Bigl(2-\bigl((T_i \lambda + 1)^2 + 1\bigr)e^{-\lambda T_i}\Bigr) \nonumber\\
&+ e^{-\lambda T_i}(T_i+T_s)^2 \Biggr) + \frac{1}{\lambda}\biggl(\frac{1 - e^{-\lambda T_s}-\lambda T_s e^{-\lambda T_s}}{e^{\lambda T_i}\bigl(1 - e^{-\lambda (T_o + T_s)}\bigr)}\biggr).
\end{align}

\section{AoI-minimized DRX service policy}\label{sec:service_policy}
\subsection{Optimization problem}
The proposed system considers two performance metrics: the sleep ratio and average AoI. It is reasonable to contemplate the ideal strategy for adjusting parameters to optimize these two metrics. Specifically, the problem under investigation is how to modify the DRX parameters to minimize average AoI while adhering to a given sleep ratio constraint. This optimization problem can be formulated as follows:
\begin{subequations}\label{prob: general_optimization_problem}
\renewcommand{\theequation}{\theparentequation\alph{equation}}
\begin{align}
\min_{T_i, T_o, T_s} \quad & f_\Delta\\
\textrm{s.t.} \quad & 1 > \gamma \ge \Bar{\gamma} > 0\label{ieq:sleep_ratio_constraint}\\
  &T_i \ge 0    \label{ieq:T_i_constraint}\\
  &T_o \ge 0    \label{ieq:T_o_constraint}\\
  &T_s \ge T_s^{\min}>0 \label{ieq:T_s_constraint},
\end{align}
\end{subequations}
where $\Bar{\gamma}$ is a given sleep ratio lower bound, and the formula of $\gamma$ follows \eqref{eq:sleep_ratio}. The function $f_\Delta$ can be $\Delta_T$ or $\Delta_P$, depending on whether the user wants to optimize TAoI or PAoI.

\subsection{Optimizing PAoI}
{We will start by optimizing the Peak Age of Information (PAoI). From \eqref{eq:PAoI_result}, the PAoI, denoted as \(\Delta_P\), can be expressed as a function of the sleep ratio \(\gamma\), sleep duration \(T_s\), and arrival rate \(\lambda\). While \(\lambda\) is a fixed parameter that we cannot alter, we can adjust the values of \(T_s\) and \(\gamma\). Notably, the peak-average AoI increases with both \(\gamma\) and \(T_s\). Therefore, we will outline the strategy for optimizing \(\Delta_P\) under a given sleep ratio constraint.}

\begin{theorem}\label{thm:DeltaP_func_prop}
To minimize the PAoI $\Delta_P$ under a minimum sleep ratio requirement $\Bar{\gamma}$, we shall always set $T_s = T_s^{\min}$, and $T_o$ and $T_i$ can be set to any non-negative values that satisfy $\gamma = \Bar{\gamma}$.
\end{theorem}
\begin{proof}

We prove the optimality of the policy via the following lemmas:

\begin{lemma}\label{lem: Delta_P_is_increasing_with_T_s}
The function $\Delta_P$ is monotonically increasing with respect to $T_s$.
\end{lemma}

\begin{proof}
To show that $\Delta_P$ increases with $T_s$, we examine the derivative of $\Delta_P$ with respect to $T_s$. Based on the simplified PAoI formula in \eqref{eq:PAoI_result_simplified}, we note that the term $e^{\lambda T_i}$, being positive constant, does not affect the monotonicity with respect to $T_s$. Therefore, it suffices to prove that:
\begin{equation}\label{ieq: original_lem1_ieq}
\begin{aligned}
    &\dfrac{\partial}{\partial T_s} \frac{\lambda T_s ( 1 - e^{-\lambda T_s})}{(1 - e^{-\lambda (T_o + T_s)})} \\
    &= \frac{\lambda e^{\lambda T_o} \left( e^{\lambda (T_o + T_s)} (e^{\lambda T_s} + \lambda T_s - 1) + 1 - (\lambda T_s + 1) e^{\lambda T_s} \right)}{(e^{\lambda(T_s+T_o)}-1)^2} > 0
\end{aligned}
\end{equation}

Given that $e^{\lambda T_o} \ge 1$ and $e^{\lambda T_s} > 1$ due to $\lambda T_o \ge 0$ and $\lambda T_s > 0$ respectively, the denominator of the expression in \eqref{ieq: original_lem1_ieq} is positive. Consequently, our focus shifts to the numerator. Because $\lambda e^{\lambda T_o} > 0$, we can remove the term without influencing the inequality's direction. Moreover, we have $e^{\lambda T_o} (e^{\lambda T_s} + \lambda T_s - 1) > 0$. As a result, we only have to prove:
\begin{align}
&e^{\lambda T_s} (e^{\lambda T_s} + \lambda T_s - 1) + 1 - (\lambda T_s + 1) e^{\lambda T_s} > 0\label{ieq: lem1_simp_1}\\
&\Longleftrightarrow (e^{\lambda T_s} - 1)^2 > 0.\label{ieq: lem1_simp_2}
\end{align}

Upon simplifying \eqref{ieq: lem1_simp_1}, we arrive at the conclusion that the inequality in \eqref{ieq: lem1_simp_2} is evidently true, given that $(e^{\lambda T_s} - 1)^2$ represents a squared term, which is always positive for $e^{\lambda T_s} \neq 1$. This non-equality holds since $\lambda T_s > 0$ ensures that $e^{\lambda T_s} > 1$. Therefore, the original inequality in \eqref{ieq: original_lem1_ieq} is satisfied, confirming that the derivative of $\Delta_P$ with respect to $T_s$ is indeed greater than zero for all $\lambda T_s > 0$.
\end{proof}

\cref{lem: Delta_P_is_increasing_with_T_s} implies we shall always set $T_s$ as small as possible to minimize PAoI $\Delta_P$. However, such $T_s$ should also satisfy the constraint of sleep ratio requirement in \eqref{ieq:sleep_ratio_constraint}. The smallest possible sleep $T_s$ is $T_s^{\min}$, and \cref{lem: T_s^min_is_available_for_all_gamma} guarantees we can always choose $T_s^{\min}$ regardless of the constraint $\Bar{\gamma}$.

\begin{lemma}\label{lem: T_s^min_is_available_for_all_gamma}
    For any given $\Bar{\gamma}$, where $1 > \Bar{\gamma} > 0$, we can find valid on-duration timer $T_o$ and inactivity timer $T_i$ that satisfy the equation $\gamma(T_o, T_i, T_s^{\min}) = \Bar{\gamma}$, where $T_s^{\min}$ is a constant representing the minimum sleep duration.
\end{lemma}

\begin{proof}
    After rearranging the equation in \eqref{eq:sleep_ratio}, we can instead prove that the following equality always holds for any $1 > \bar{\gamma} > 0$:
     \begin{equation}\label{eq: rearranged_sleep_ratio_for_proving_T_s^min}
        \lambda T_s^{\min} \left( \frac{1}{\Bar{\gamma}} - 1\right) + 1 - e^{-\lambda T_s^{\min}} = e^{\lambda T_i}\left(1 - e^{-\lambda (T_o+T_s^{\min})}\right).
     \end{equation}
    
    We notice that the left-hand side of \eqref{eq: rearranged_sleep_ratio_for_proving_T_s^min} has the minimum of $1 - e^{-\lambda T_s^{\min}}$ when $\Bar{\gamma} \to 1$, and the maximum can go to infinity as $\Bar{\gamma} \to 0$. The right-hand side, depicting the effect of remaining DRX timers $T_o$ and $T_i$, is adaptable: it also approaches the minimum value of $1 - e^{-\lambda T_s^{\min}}$ as both $T_o$ and $T_i$ approach zero and can be adjusted upwards by increasing $T_o$ and/or $T_i$ to match the left-hand side for any $\Bar{\gamma}$. If the left-hand side is smaller than one, it is even possible to only increase $T_o$ without rising $T_i$.

    {This mechanism allows for the adjustment of \( T_o \) and \( T_i \) to meet the required conditions for any given value of \(\Bar{\gamma}\) within the specified bounds. This is crucial because it demonstrates that, regardless of the constraint imposed by \(\Bar{\gamma}\), there is always a feasible combination of \( T_o \) and \( T_i \) that permits the selection of \( T_s^{\min} \).}
     
\end{proof}

So far, we have shown the optimality of choosing $T_s = T_s^{\min}$, but the criteria for choosing $T_o$ and $T_i$ remains unclear. According to the PAoI formula in \eqref{eq:PAoI_result}, the PAoI function can also be expressed by $\gamma$ and $T_s$, while $\gamma$ is a function of $T_o, T_i$ and $T_s$. By fixing $T_s = T_s^{\min}$, we find that choosing $\gamma = \Bar{\gamma}$ is optimal in \cref{lem: chossing_sleep_ratio_as_min_is_optimal}. 

\begin{lemma}\label{lem: chossing_sleep_ratio_as_min_is_optimal}
    Optimal parameter settings for $\Delta_P$ should let $\gamma$ to be the minimum $\gamma$ that satisfies the constraint in \eqref{ieq:sleep_ratio_constraint}. That is, $\gamma = \Bar{\gamma}.$
\end{lemma}

\begin{proof}
    We will show that $\Delta_P$ is increasing with $\gamma$ assuming $T_s$ is fixed. That is, we shall prove:
    
    \begin{equation}\label{ieq:partial_derivative_DeltaP_wrt_gamma}
        \dfrac{\partial \Delta_P}{\partial \gamma} = \dfrac{{\lambda}T_\text{s}^2\cdot\left(1-e^{-{\lambda}T_\text{s}}\right)}{\left(\left(1-\gamma\right)\lambda T_s + \gamma\left(1 - e^{-\lambda T_s}\right)\right)^2} > 0
    \end{equation}

     Because $\lambda T_s > 0$, we have $1 > 1 - e^{-\lambda T_s} > 0$. Combining with $1 > \gamma > 0$, we conclude that the denominator in \eqref{ieq:partial_derivative_DeltaP_wrt_gamma} must be greater than 0. Furthermore, since $1 - e^{-\lambda T_s} > 0$, the numerator is also positive. Consequently, the inequality in \eqref{ieq:partial_derivative_DeltaP_wrt_gamma} holds. Therefore, we should select the value of $T_o, T_i$ and $T_s$ carefully so that the sleep ratio $\gamma$ equals the required sleep ratio lower bound $\Bar{\gamma}$ to minimize $\Delta_P$. 
\end{proof}

As a result, we only have to choose valid $T_o$ and $T_i$ to make sure $\gamma(T_o, T_i, T_s^{\min}) = \Bar{\gamma}$. \cref{lem: T_s^min_is_available_for_all_gamma} has shown it is possible. Then, the parameters of $T_s = T_s^{\min}$ and $\gamma = \Bar{\gamma}$ can indeed minimize $\Delta_P$ by Lemma \cref{lem: Delta_P_is_increasing_with_T_s,lem: chossing_sleep_ratio_as_min_is_optimal}. 

\end{proof}

According to \cref{thm:DeltaP_func_prop}, we propose a practical PAoI minimized DRX service policy. We first fix the sleep time to the minimum possible value $T_{s}^{\min}$ and inactivity timer $T_i = 0$, and we can derive the corresponding proposed on-duration timer $T_o^\star$ under a given sleep ratio lower bound $\Bar{\gamma}$ by \eqref{eq:sleep_ratio}:
\begin{equation}\label{eq:PAoI_minimized_on_duration}
    T_o^\star = \frac{1}{\lambda}\log\left(\frac{\Bar{\gamma}}{\Bar{\gamma}-(1-\Bar{\gamma})T_s^{\min} \lambda e^{T_{s}^{\min}\lambda}}\right).
\end{equation}

The proposed on-duration timer $T_o^\star$ should always be greater or equal to zero. By organizing \eqref{eq:PAoI_minimized_on_duration}, we find that there exists a sleep ratio threshold $\gamma_{\text{th}}$ to guarantee $T_o^\star \ge 0$:
\begin{equation}\label{eq:gamma_threshold}
    \gamma_{\text{th}} = \frac{\lambda T_{s}^{\min}e^{\lambda T_{s}^{\min}}}{\lambda T_{s}^{\min}e^{\lambda T_{s}^{\min}}+1}.
\end{equation}

If the required sleep ratio is lower than $\gamma_{\text{th}}$, even if $T_o$ is set to infinity and $T_s$ is set to the minimum value, it is not possible to make the ratio of the UE in sleep smaller than the required sleep ratio $\gamma$. Therefore, we inevitably need to set $T_i$ larger than 0. By setting $T_o\to\infty$ and $T_s = T_{s}^{\min}$, the corresponding proposed inactivity timer $T_i^\star$ calculated by \eqref{eq:sleep_ratio} is
\begin{equation}\label{eq:proposed_inactive}
    T_i^\star = \frac{1}{\lambda}\log\left(1+\frac{1-\Bar{\gamma}}{\Bar{\gamma}}T_{s}^{\min}\lambda-e^{-\lambda T_{s}^{\min}}\right).
\end{equation}

Consequently, by combining \eqref{eq:PAoI_minimized_on_duration} to \eqref{eq:proposed_inactive}, we propose an intuitive and easy-to-implement PAoI-minimized DRX service policy $\pi^\star_P(\gamma)$, which can give the best parameters setting of the DRX mechanism to minimize average PAoI as the following:
\begin{equation}\label{eq: PAoI_optimizing_policy}
\begin{aligned}
    \pi^\star_P(\Bar{\gamma}) =     
            \begin{cases}
            (T_o^\star, 0, T_{s}^{\min}) & \Bar{\gamma} > \gamma_{\text{th}}\\
            (\infty, T_i^\star, T_{s}^{\min}) & \text{otherwise.}
            \end{cases}
    \end{aligned}
\end{equation}

\subsection{Optimizing TAoI}

In this section, we explore the challenges and methodologies in solving the optimization problem for TAoI, characterized by its non-convex objective function and feasible region. Despite the inherent complexities associated with non-convex problems, we have employed a series of program simulations to identify the optimal solution under various settings. The proof of the non-convexity is discussed in \cref{thm: Delta_T_non_convex}.

\begin{theorem}\label{thm: Delta_T_non_convex}
    The function $\Delta_T$ is non-convex. The feasible region in optimization problem \eqref{prob: general_optimization_problem} is non-convex.
\end{theorem}
\begin{proof}
    See Appendix~\ref{apd: proof_of_Delta_T_non_convex}.
\end{proof}

{Insights from \cite{Tang2023usePAoIforTAoI} demonstrate that the PAoI optimization scheme, which often provides a simpler closed-form solution, can be leveraged to enhance TAoI optimization. We adopt a similar strategy by first obtaining the optimal PAoI scheme and then modifying it for TAoI optimization.} We first apply the policy obtained in the section on optimizing PAoI to simulate its performance of TAoI in \cref{fig:scatter_TAoI}. {While this policy is relevant due to the characteristics of AoI, we observe that since $\Delta_T$ is not monotonically increasing concerning both $T_s$ and $\gamma$,} the strategy optimal for PAoI is not applicable in certain regions. Based on our simulations, we found that in the regions where $\gamma \ge \gamma_{\text{th}}$, especially when $\gamma$ is close to $\gamma_{\text{th}}$, increasing $T_s$ and adjusting $T_o$ to infinity can lead to an improvement in TAoI compared to using the minimum sleep strategy. Another region is when $\gamma < \gamma_{\text{th}}$, where increasing $T_i$ can paradoxically lead to an increase, rather than a decrease, in TAoI. Therefore, within this range, increasing $\gamma$ to $\gamma_{\text{th}}$ can result in a better sleep ratio and a lower TAoI.

In the specific context where \(\gamma \ge \gamma_{\text{th}}\), our simulation indicates that the traditional method of minimizing sleep time is not optimal in this domain. Instead, we propose an alternative strategy that increases \(T_s\) and extends \(T_o\) towards infinity. We define the policy with an infinite on-duration timer as $\pi_{\text{IO}}$. Explicitly, it can be written as
\begin{equation}\label{eq: infinite_T_o_policy}
\pi_{\text{IO}}(\gamma) = (T_o^{\text{IO}}, T_i^{\text{IO}}, T_s^{\text{IO}}) = (\infty, 0, T_s^{\text{IO}}).
\end{equation}

It is necessary to derive the sleep time for the infinite on-duration timer policy, $T_s^{\text{IO}}$. According to the formula for the sleep ratio given in \eqref{eq:sleep_ratio}, by setting $T_i=0$ and $T_o=\infty$, for a given sleep ratio $\gamma$, we can obtain its inverse function with respect to $T_s$, which is expressed as follows:
\begin{equation}
T_s^{\text{IO}} = \frac{1}{\lambda}W_0\left(\frac{\gamma}{1-\gamma}\right),
\end{equation}
where $W_0\left(\cdot\right)$ is the Lambert W function, the inverse function for $y=f(x)=xe^x$ when $y \ge 0$.

\begin{figure}
    \centering
    \includegraphics[width=\linewidth]{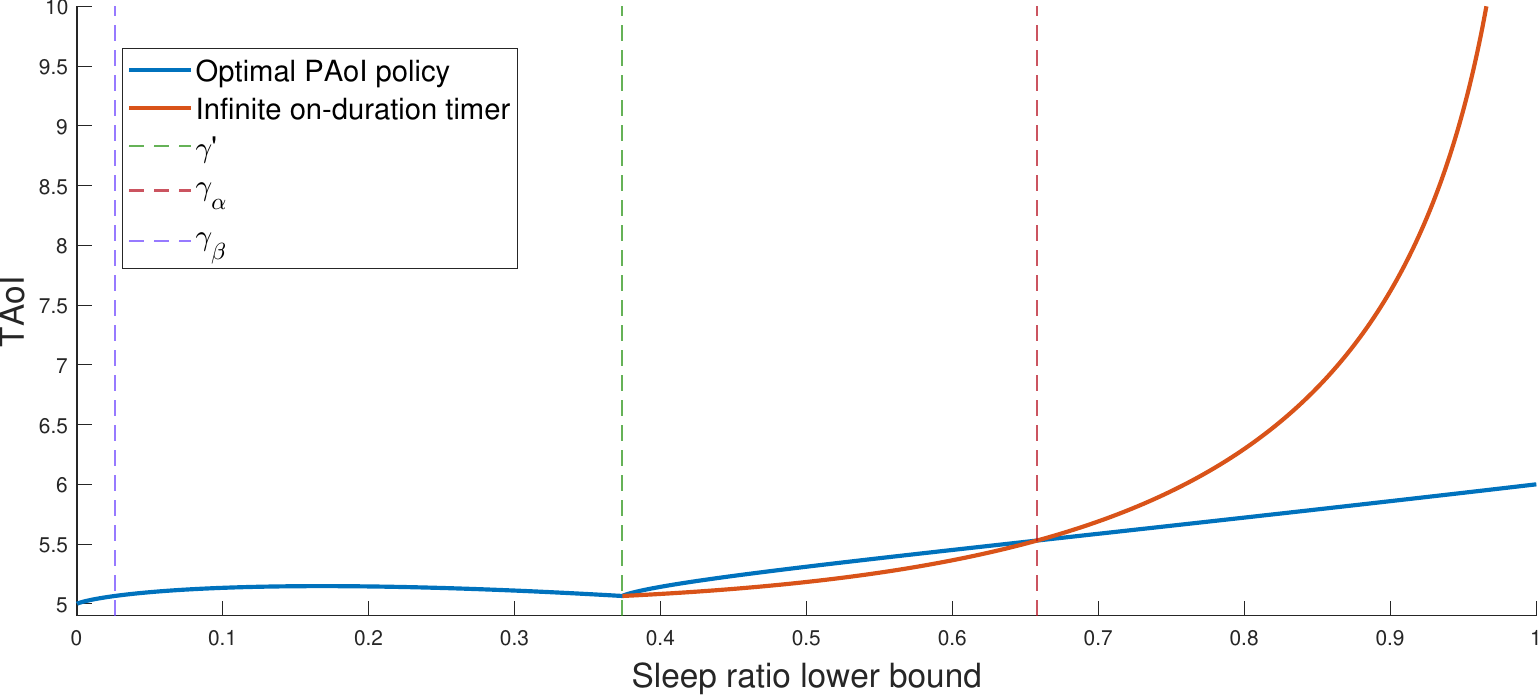}
    \caption{The comparison of optimal PAoI policy and infinite on-duration timer policies with respect to TAoI. We set $\lambda = 0.2$ and $T_s^{\min} = 2$ in this simulation.}
    \label{fig:MS_and_IO_policies_comparison}
\end{figure}

To further investigate which policy to use, we present another simulation regarding these two policies in \cref{fig:MS_and_IO_policies_comparison}. Focusing on the simulation on TAoI, we notice that the TAoI of the infinite on-duration timer policy is extremely high if the sleep ratio target is high. However, after a certain sleep ratio threshold, defined as $\gamma_\alpha$, the infinite on-duration timer policy outperforms the minimum-sleep-time policy. Therefore, a natural problem is finding the exact value of $\gamma_\alpha$. To get the analytical solution of $\gamma_\alpha$, it requires to solve the equation of $\Delta_T(\pi_{P}^{\star}(\gamma_\alpha)) = \Delta_T(\pi_{\text{IO}}(\gamma_\alpha))$. It is sophisticated due to the complicated structure of $\Delta_T$. Therefore, we propose a practical algorithm, \cref{Alg: Transition_point}, to address the issue.

\begin{algorithm}\small
\SetAlgoLined
\KwResult{Value of \( \gamma^\star \) where \( \Delta_T(\pi_1 (\gamma^\star)) = \Delta_T(\pi_2(\gamma^\star))\) with \( \Delta_T(\pi_1(\gamma_{\text{high}})) \ge \Delta_T(\pi_2(\gamma_{\text{high}})) \) and \( \Delta_T(\pi_1(\gamma_{\text{low}})) \le \Delta_T(\pi_2(\gamma_{\text{low}})) \)}
\textbf{Function} FindSleepRatioThreshold($\pi_1, \pi_2, \gamma_{\text{low}}, \gamma_{\text{high}}, \epsilon$)\\
 \While{$\text{abs}(\gamma_{\text{high}} - \gamma_{\text{low}}) > \epsilon$}{
  $\gamma_{\text{mid}} \gets (\gamma_{\text{low}} + \gamma_{\text{high}}) / 2$\;
  \eIf{$\Delta_T(\pi_1(\gamma_{\text{mid}})) > \Delta_T(\pi_2(\gamma_{\text{mid}}))$}{
   $\gamma_{\text{high}} \gets \gamma_{\text{mid}}$\;
   }{
   $\gamma_{\text{low}} \gets \gamma_{\text{mid}}$\;
  }
 }
 \Return $\gamma_{\text{mid}}$\;
\caption{Solve Sleep Ratio Threshold in Policies}\label{Alg: Transition_point}
\end{algorithm}

Regarding the complexity of \cref{Alg: Transition_point}, since we have the closed-form solution of $\Delta_T$, the time complexity for line~4 is only $\mathcal{O}(1)$. \cref{Alg: Transition_point} is essentially a binary search algorithm. When applied to functions defined over a continuous domain, the binary search algorithm exhibits a complexity primarily influenced by the desired precision, denoted as \( \epsilon \). Each iteration of the algorithm halves the search interval, and thus the number of iterations needed to reduce the initial interval \([ \gamma_{\text{low}}, \gamma_{\text{high}} ]\) to a size smaller than \( \epsilon \) can be estimated by \( \log_2 \left(\frac{\gamma_{\text{high}} - \gamma_{\text{low}}}{\epsilon} \right) \). We conclude the complexity of \cref{Alg: Transition_point} is extremely low and can be practically used in the real environment.

By applying \cref{Alg: Transition_point}, we can find the exact value of $\gamma_\alpha$ by the function FindSleepRatioThreshold($\pi_{\text{IO}}, \pi_{P}^\star, \gamma_{\text{th}}, 1, \epsilon$). Therefore, we conclude the optimal policy for TAoI when $\gamma > \gamma_{\text{th}}$ can be divided into two parts. If $\gamma > \gamma_\alpha$, we should adopt $\pi_P^\star(\gamma)$ used in optimal PAoI policy. On the other hand, when $\gamma_\alpha \ge \gamma > \gamma_{\text{th}}$, using $\pi_{\text{IO}}(\gamma)$ can obtain a better performance.

When \(\gamma \leq \gamma_{\text{th}}\), it is interesting to note that as \(\gamma\) approaches \(\gamma_{\text{th}}\), employing the optimal PAoI policy results in a higher TAoI. This indicates that strategies to increase the inactive timer \(T_i\) are not optimal under TAoI considerations. From the results shown in \cref{fig:scatter_TAoI}, it is also observed that neither increasing \(T_i\) significantly, nor decreasing the on-duration timer \(T_o\), or increasing the sleep time \(T_s\) improves TAoI performance. Hence, we propose that for \(\gamma \leq \gamma_{\text{th}}\), there might exist an interval where using settings of \(\gamma_{\text{th}}\) is more beneficial than those of \(\gamma\) itself. This also suggests that devices may achieve better TAoI performance with a sleep ratio higher than the lower bound sleep ratio \(\bar{\gamma}\). We define the sleep ratio threshold of this interval as \(\gamma_\beta\). The location of \(\gamma_\beta\) is also indicated in \cref{fig:MS_and_IO_policies_comparison}. We define a constant sleep ratio policy, \(\pi_{\text{CS}}(\gamma) = (\infty, 0, T_s^{\text{min}})\), which always returns the optimal settings at \(\gamma_{\text{th}}\). Therefore, \(\gamma_\beta\) can be determined by the function FindSleepRatioThreshold\((\pi_P^\star, \pi_{\text{CS}}, 0, \gamma_{\text{th}}, \epsilon)\) in \cref{Alg: Transition_point}. Thus, we conclude that the optimal TAoI policy is as follows:

\begin{equation}\label{eq: improved_TAoI-based_policy}
    \begin{aligned}
    \pi^\star_T(\Bar{\gamma}) =     
            \begin{cases}
            \pi_P^\star(\Bar{\gamma}) = (T_o^\star, 0, T_s^{\min}) &, 1 > \Bar{\gamma} > \gamma_\alpha\\
            \pi_{\text{IO}}(\Bar{\gamma}) = (\infty, 0, T_s^{\text{IO}})&, \gamma_\alpha \ge \Bar{\gamma} > \gamma_{\text{th}}\\
            \pi_{\text{CS}}(\Bar{\gamma}) = (\infty, 0, T_s^{\text{min}}) &, \gamma_{\text{th}} \ge \Bar{\gamma} > \gamma_\beta \\
            \pi_P^\star(\Bar{\gamma}) = (\infty, T_i^\star, T_{s}^{\min}) &, \gamma_\beta \ge \Bar{\gamma} > 0.
            \end{cases}
    \end{aligned}
\end{equation}

\section{Simulations and AoI performance analysis}\label{sec:simulations}
In this section, we perform simulations to confirm that PAoI and TAoI follow similar variation trends with DRX parameter adjustments. We demonstrate that our closed-form solutions for PAoI and TAoI are consistent with Monte-Carlo simulation results. Furthermore, the simulations reveal that the proposed optimal PAoI policy and the improved TAoI-based policy are effective in reducing PAoI and TAoI, respectively, within a specified sleep ratio. We also examine the effects of these AoI-minimization policies on network delay, noting that they do not reduce delay, thus distinguishing between AoI and delay metrics. Lastly, we observe that under high arrival rates, the sleep ratio thresholds in the improved TAoI-based policy suggest potential convergence between the two AoI-minimization policies.

\subsection{Evaluation Methodology}

\begin{table}\tabcolsep=.5ex
    \centering
    \caption{DRX simulation parameters in \cref{subsec: AoI_sleepratio_sim,subsec: delay_sleepratio_sim}}
    \begin{tabular}{lp{.69\columnwidth}}
    \toprule
        Parameter & Values (ms)  \\
    \midrule
       On-duration timer $T_o$ & 0.01, 0.1, 0.2, 0.3, 0.4, 0.5, 0.6, 0.7, 0.8, 0.9, 1, 2, 3, 4, 5, 6, 10, 20, 30, 40, 50, 60\\
       Inactivity timer $T_i$ &0, 1, 2, 3, 4, 5, 6, 10, 20, 30, 40, 50, 60\\
       DRX sleep time $T_s$ &2, 3, 4, 5, 6, 8, 10, 12, 14, 16, 18, 20, 32, 40, 64, 80\\
    \bottomrule
    \end{tabular}
    \label{tab:DRX_parameters}
\end{table}

All the simulations are conducted in MATLAB. The arrival rate for the following simulations is $\lambda = 0.2$ packet/ms, except for \cref{subsec: sleepratio_thres_wrt_rates} assuming a varying rate.

In \cref{sec: PAoI_TAoI}, we adjust the settings of DRX parameters to see how they affect PAoI and TAoI. The theoretical values of PAoI and TAoI are obtained by \eqref{eq:PAoI_result_simplified} and \eqref{eq:closed_form_DeltaT}, and the simulation values of PAoI and TAoI can be calculated via Monte-Carlo simulation by \eqref{eq:PAoI_formula} and \eqref{eq:TAoI_formula}, respectively. To get more stable results, every TAoI and PAoI sample point is averaged over $10^5$ runs, with each run having the total simulation time length of $\tau=10^9$ ms.

In \cref{subsec: AoI_sleepratio_sim} and \cref{subsec: delay_sleepratio_sim}, we analyze the impact of DRX settings on average AoI against sleep ratio and delay against sleep ratio, respectively. Each point plotted corresponds to a unique combination of DRX parameters listed in \cref{tab:DRX_parameters}, positioned according to their simulated outcomes in terms of average AoI or delay, and sleep ratio. {The DRX parameters in \cref{tab:DRX_parameters} are selected following the 3GPP standard \cite{3gpp.38.331}, which focuses on idealized DRX cycles without processing or OAI (over-the-air) delays to simplify the evaluation of DRX behaviors.} We also simulate the performance of optimal PAoI and improved TAoI-based policies according to \eqref{eq: PAoI_optimizing_policy} and \eqref{eq: improved_TAoI-based_policy}, with $\gamma_{\text{th}} = 0.3737$ derived from a $T_{s}^{\min}$ of $2$ ms in \cref{tab:DRX_parameters}. Data visualization employs color gradients and shapes to indicate variations in sleep time and the inactive timer, excluding on-duration timer details.

{We can determine the system's lower bound for the average AoI by assuming DRX is not applied. In this scenario, the UE receives every packet without delay. Consequently, the effective arrival rate matches the original arrival rate, the inter-reception time is modeled by an exponential random variable with rate \(\lambda\), and the delay is zero.} As a result, the lower bound of average AoI $\Delta_{LB}$ for both PAoI and TAoI is
\begin{equation}
    \Delta_{LB} = 0 + \frac{1}{\lambda} = \frac{\lambda}{2} \cdot \frac{2}{\lambda^2} + 0 = \frac{1}{\lambda}.
\end{equation}

Since we have $\lambda = 0.2$ packet/ms, $\Delta_{LB} = 5$ ms is the minimum achievable average AoI for both PAoI and TAoI in the following simulations.

In \cref{subsec: sleepratio_thres_wrt_rates}, we fix the minimum sleep time as $2$ ms by \cref{tab:DRX_parameters} and vary the rates to obtain different $\gamma_{\text{th}}$ from \eqref{eq:gamma_threshold}. $\gamma_\alpha$ and $\gamma_\beta$ are then calculated via the function FindSleepRatioThreshold($\pi_{\text{IO}}, \pi_{P}^\star, \gamma_{\text{th}}, 1, \epsilon$) and FindSleepRatioThreshold\((\pi_P^\star, \pi_{\text{CS}}, 0, \gamma_{\text{th}}, \epsilon)\), respectively. The tolerance $\epsilon$ was set to $10^{-7}$.

{In \cref{subsec: opt_avgAoI_wrt_rates}, we further analyze the impact of packet generation rates on PAoI and TAoI under a fixed sleep ratio, adjusting DRX parameters according to the Optimal PAoI and Improved TAoI-based policies.}

{In \cref{subsec:multiuser_DRX}, we extend our study to multi-user DRX scenarios, incorporating a scheduling mechanism to address channel constraints. This multi-user setup, further analyzed in Appendix \ref{apd:AoI_under_multiuser}, uses a FCFS policy to manage channel access for multiple UEs, allowing us to evaluate TAoI and PAoI performance under contention.}

\subsection{PAoI and TAoI comparisons}\label{sec: PAoI_TAoI}
\begin{figure*}
     \centering
     \subfigure[$T_i = 5$ ms, $T_s=5$ ms\label{fig:fix_To}]{\includegraphics[width=.3\linewidth]{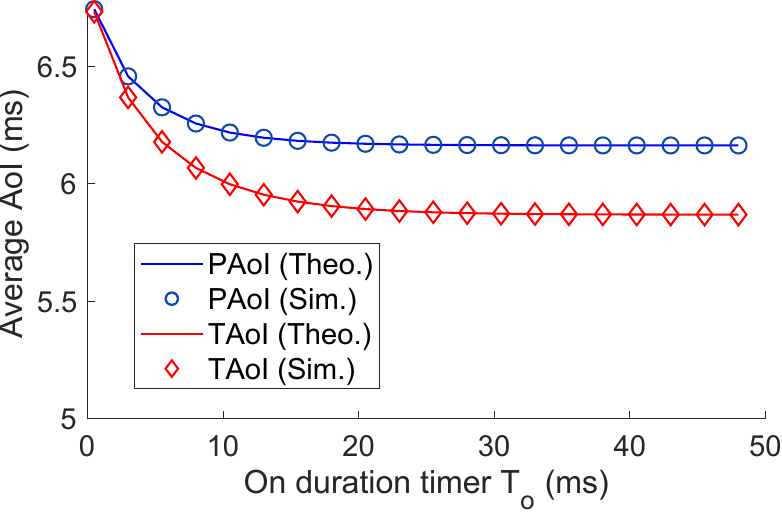}}
     \hfill
     \subfigure[$T_o = 5$ ms, $T_s=5$ ms\label{fig:fix_Ti}]{\includegraphics[width=.3\linewidth]{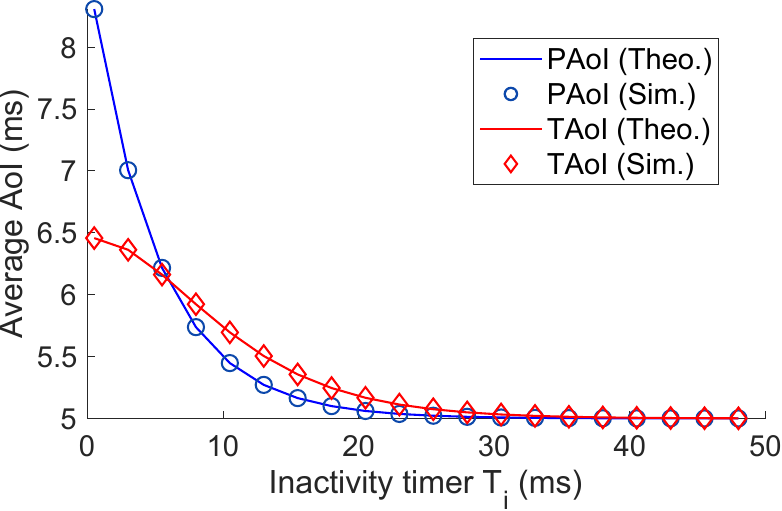}}
     \hfill
     \subfigure[$T_o = 5$ ms, $T_i=5$ ms\label{fig:fix_Ts}]{\includegraphics[width=.3\linewidth]{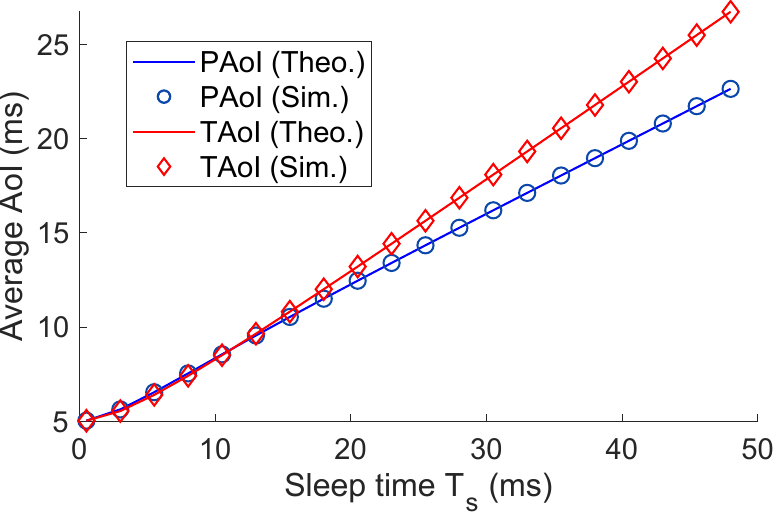}}
        \caption{PAoI and TAoI with respect to different DRX parameter settings}
        \label{fig:PAoI_TAoI}
\end{figure*}
 \cref{fig:PAoI_TAoI} illustrates that the behavior of both PAoI and TAoI are similar irrespective of the adjustments made to these parameters. Furthermore, the congruence between theoretical predictions and empirical observations validates the accuracy of our analytical models. \cref{fig:fix_To} suggests elevating $T_o$ to substantial levels leads to the stabilization of average AoI at a certain plateau, yet it fails to attain the theoretical lower bound $\Delta_{LB}$. Conversely, \cref{fig:fix_Ti} demonstrates that increasing $T_i$ enables the AoI to reach $\Delta_{LB}$. This phenomenon occurs because the inactivity timer, which resets with each packet reception during the inactivity period, prolongs the duration of the inactivity state when $T_i$ is extended. However, this strategy comes at the expense of a reduced sleep ratio, indicating a trade-off between AoI and energy efficiency. Lastly, the analysis presented in \cref{fig:fix_Ts} reveals that augmenting the sleep duration $T_s$ of the UE exerts a significant influence on average AoI.

\subsection{Average AoI and sleep ratio performance analysis}\label{subsec: AoI_sleepratio_sim}
\begin{figure*}
    \centering
    \includegraphics[width=\linewidth]{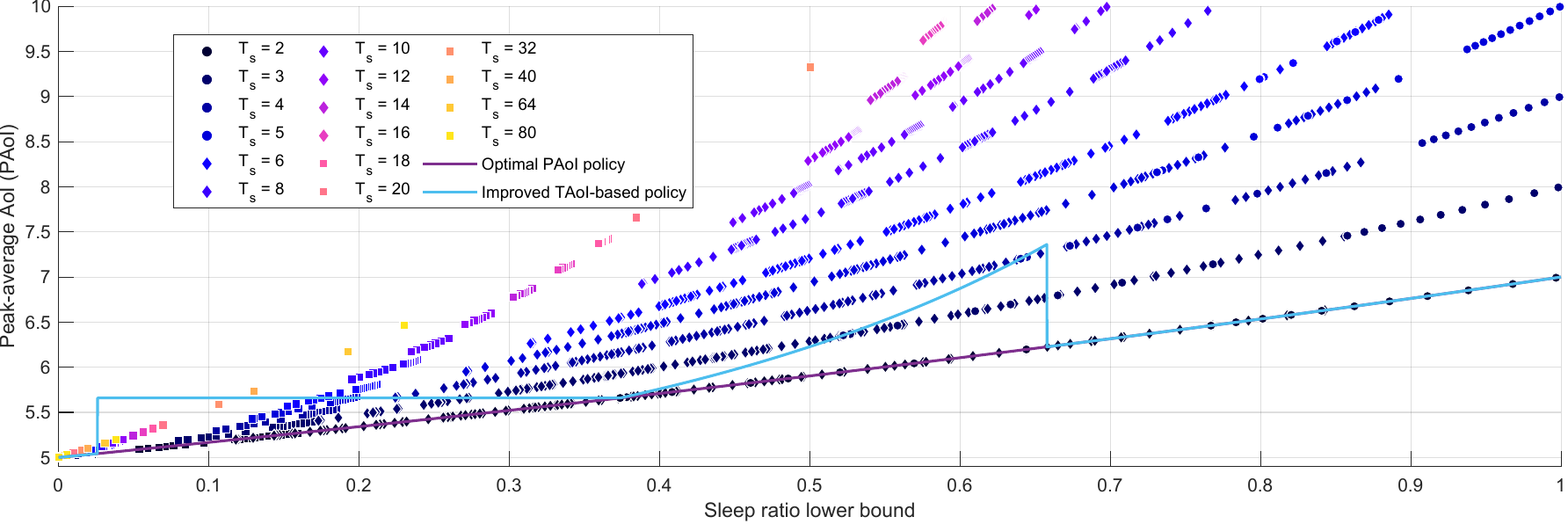}
    \caption{PAoI and sleep ratio with different DRX parameter settings. The points are colored by their DRX sleep time, and the shape of the data points indicates their inactivity timer. The circle points represent $T_i = 0$, the diamond points mean $0<T_i<10$, and the square points have $10\le T_i <100$.}
    \label{fig:scatter_PAoI}
\end{figure*}

\begin{figure*}
    \centering
    \includegraphics[width=\linewidth]{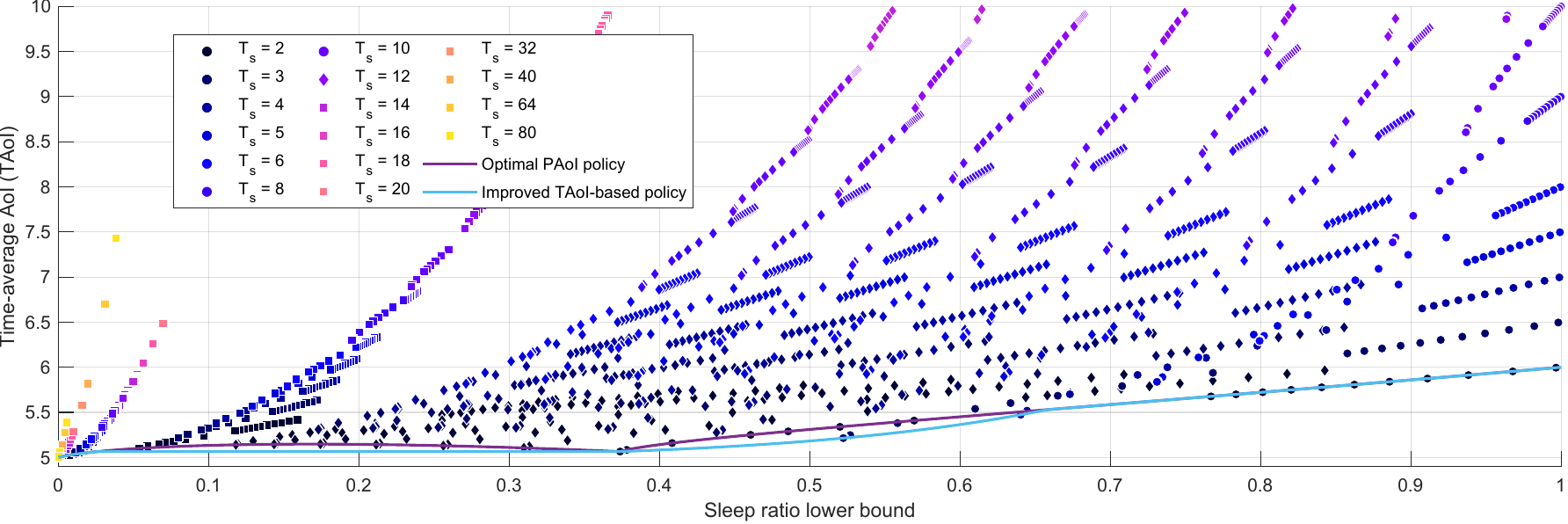}
    \caption{TAoI and sleep ratio with different DRX parameter settings. The points are colored by their DRX sleep time, and the shape of the data points indicates their inactivity timer. The circle points represent $T_i = 0$, the diamond points mean $0<T_i<10$, and the square points have $10\le T_i <100$.}
    \label{fig:scatter_TAoI}
\end{figure*}

In \cref{fig:scatter_PAoI}, we first analyzed the situation regarding PAoI. It is noticeable that under all sleep ratios, the optimal PAoI policy, which sets $T_s = T_s^{\min}$, can indeed minimize PAoI effectively. Regarding the data points, firstly, the ones with the darkest color, which correspond to the lowest sleep time settings, maintain the lowest PAoI under a fixed sleep ratio. Additionally, these darkest colored points include all shapes, indicating that under a confirmed sleep ratio, neither inactive timer nor on-duration timer affects PAoI. Interestingly, when $\Bar{\gamma}$ is between $0$ and $0.1$, there are only square points. This is because when the requirement for sleep ratio is extremely low, even increasing the on-duration timer significantly cannot meet the requirement; instead, increasing the inactive timer is the only option. This can be seen in \cref{fig:fix_To,fig:fix_Ti}. In summary, \cref{fig:scatter_PAoI} shows that PAoI is only affected by sleep ratio and sleep time, and the optimal PAoI policy that minimizes these two factors can indeed minimize PAoI under the constraint of sleep ratio.

In \cref{fig:scatter_TAoI}, the distribution of TAoI is shown. In this figure, the values of $\gamma_\alpha$ and $\gamma_\beta$ are $0.6578$ and $0.0259$, respectively. We compared a more naive optimal PAoI policy with the optimal TAoI policy. We found that the optimal TAoI policy indeed achieves a lower TAoI than the optimal PAoI policy between $\gamma_\alpha$ and $\gamma_\beta$, with all data points lying above the optimal TAoI policy, confirming its optimality. Regarding the data points, it is evident that maintaining the lowest sleep time still has advantages. However, between $\gamma_{\text{th}}$ and $\gamma_\alpha$, it is necessary to increase the sleep time, as in this case when $\Bar{\gamma} = \gamma_\alpha$, where $T_s^{\text{IO}} = 4.17$ ms. Additionally, even though some square data points between $\gamma_\beta$ and $\gamma_{\text{th}}$ have the smallest TAoI, they are still greater than the TAoI when setting the inactive timer to $0$, as indicated by the blue horizontal line of the optimal TAoI policy. Overall, \cref{fig:scatter_TAoI} confirms that the optimal TAoI policy indeed brings a lower TAoI, and unlike PAoI, minimizing sleep ratio and sleep time is not always beneficial in the case of TAoI.

\subsection{Delay performance with AoI-minimized policies}\label{subsec: delay_sleepratio_sim}

\begin{figure*}
    \centering
    \includegraphics[width=\linewidth]{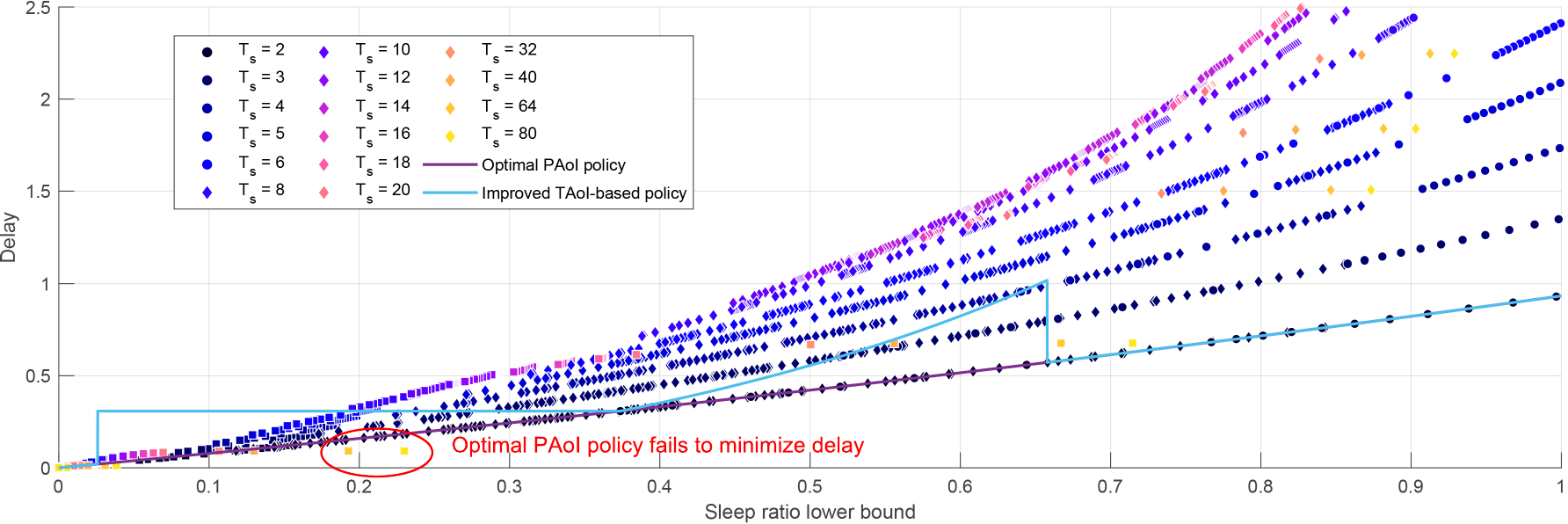}
    \caption{Delay and sleep ratio with different DRX parameter settings. The points are colored by their DRX sleep time, and the shape of the data points indicates their inactivity timer. The circle points represent $T_i = 0$, the diamond points mean $0<T_i<10$, and the square points have $10\le T_i <100$.}
    \label{fig:scatter_delay}
\end{figure*}

As we previously discussed, the delay is different from AoI. However, since they have similarities, it is still interesting to review the performance of our AoI-minimized policies for delay. The results are shown in \cref{fig:scatter_delay}. The special setting policies designed for improved TAoI-based policy cannot help to minimize the delay. While the optimal PAoI policy seems to perform great in most cases, it cannot effectively optimize delay when the sleep ratio is low. It is clear that there exists some yellow and square data points have delays lower than the optimal PAoI policy. Since our work focuses on optimizing average AoI, we will only give qualitative explanations instead of rigorous proof. From \eqref{eq:delay_result_simplified} and \eqref{eq:PAoI_result_simplified}, if $T_o$ is big enough, the term $1 - e^{-\lambda (T_o+T_s)}$ will approach $1$. Then, the delay and PAoI under the cases will become
\begin{align}
    \mathbb{E}[D] &\approx \frac{1}{\lambda} \left(e^{-\lambda T_i} \left(1 - e^{-\lambda T_s} - \lambda T_s e^{-\lambda T_s}\right)\right)\\
    \Delta_P &\approx \frac{1}{\lambda} \left(1 + e^{-\lambda T_i} \lambda T_s \left(1 - e^{-\lambda T_s} \right)\right).
\end{align}

To maintain the same sleep ratio, we should increase $T_i$ and $T_s$ simultaneously. From the above equations, the larger $T_i$ is more beneficial to both metrics. On the other hand, if $T_s$ increases, the function $1 - e^{-\lambda T_s} - \lambda T_s e^{-\lambda T_s}$ will ultimately converge to $1$, while the function $\lambda T_s \left(1 - e^{-\lambda T_s}\right)$ will increase linearly when $T_s$ is big enough. As a result, to minimize delay, we do not have to choose a small $T_s$. Instead, selecting a large $T_i$ can be ideal when the sleep ratio is low. However, the strategy is not applicable when it comes to optimizing PAoI, as the large $T_s$ will make $\Delta_P$ increase more significantly.

Taking a broader, systematic viewpoint, the freshest packet is always received when the UE stays in the DRX sleep state. This property ensures that the delay in packet reception does not surge significantly, even with a large $T_s$. Nonetheless, a larger $T_s$ suggests a prolonged period without information updates, leading to an inevitable rise in AoI. Therefore, it is crucial to acknowledge that strategies for minimizing delay differ from those aimed at reducing PAoI in this context.

\subsection{Analysis of sleep ratio thresholds under varying rates}\label{subsec: sleepratio_thres_wrt_rates}

\begin{figure}
    \centering
    \includegraphics[width=\linewidth]{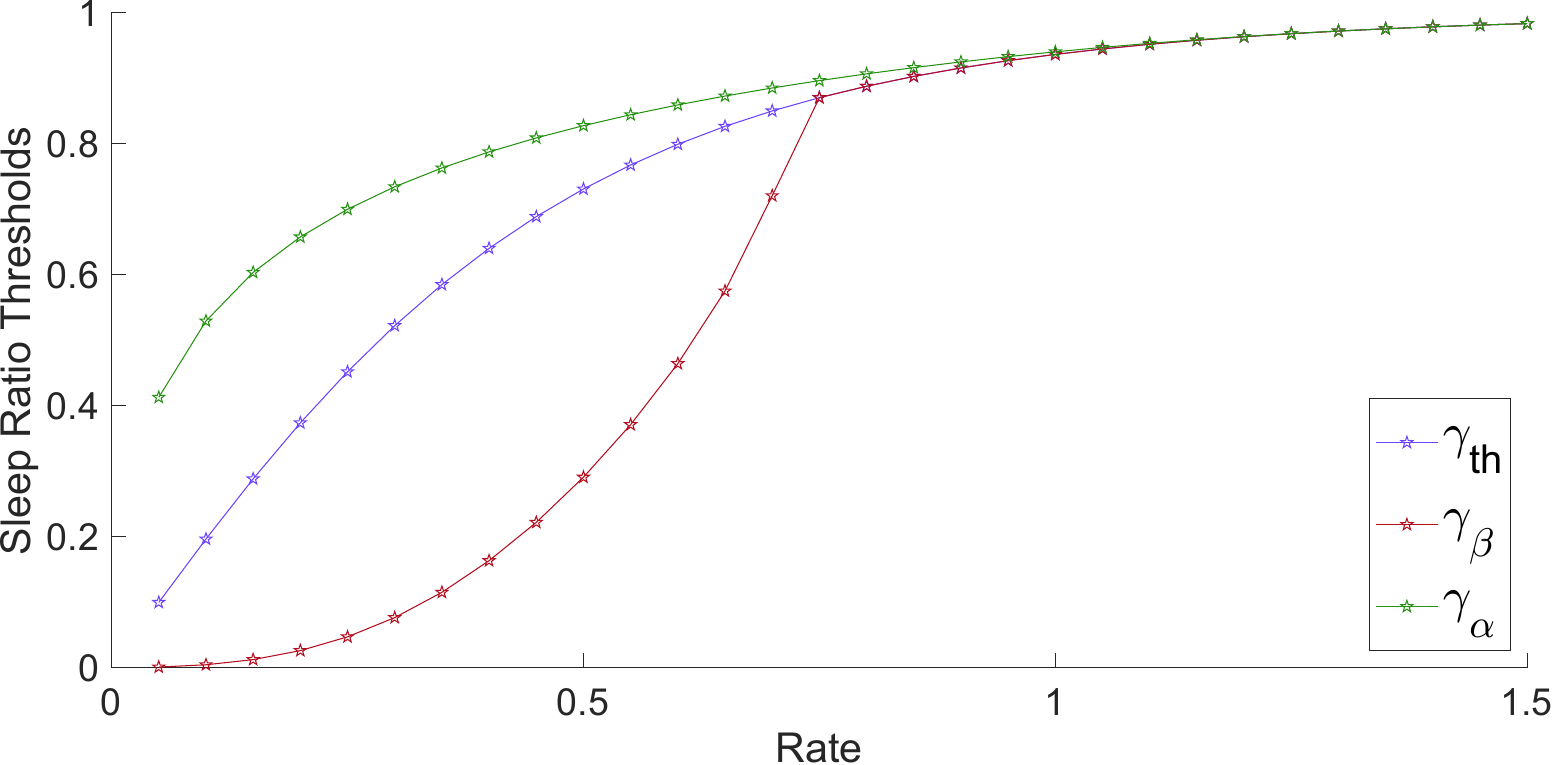}
    \caption{The sleep ratio thresholds with respect to arrival rate $\lambda$.}
    \label{fig:sleep_ratios_wrt_rates}
\end{figure}

The sleep ratio thresholds are influenced by the rate $\lambda$ and the minimum sleep time $T_s^{\min}$. Since $T_s^{\min}$ is mostly a fixed parameter of the system, in this section, we aim to observe the performance of sleep ratio thresholds in response to different rates. In \cref{fig:sleep_ratios_wrt_rates}, rates range from $\lambda=0.05$ to $1.5$, with simulations at every increment of $0.05$. The values of $\gamma_{\text{th}}$, $\gamma_\alpha$, and $\gamma_\beta$ are represented by purple, green, and red lines, respectively. Firstly, $\gamma_\beta$ starts near zero and sharply ascends, coinciding with the purple line at $\lambda=0.75$. This implies that for $\lambda \ge 0.75$, we can directly follow the optimal PAoI policy for $\Bar{\gamma} < \gamma_{\text{th}}$ without considering the increase in $T_i$ leading to higher TAoI. On the other hand, $\gamma_{\alpha}$ and $\gamma_{\text{th}}$ rise more slowly at higher rates and gradually converge, overlapping after $\lambda = 1.2$. The convergence of the three lines indicates that at sufficiently high rates, there is no difference in TAoI performance between the optimal PAoI policy and the optimal TAoI policy. However, at lower rates, the characteristics of TAoI still need to be considered, and the infinite on-duration timer policy and constant sleep ratio policy should be appropriately adopted.

\subsection{Impact of Packet Generation Rate on PAoI and TAoI under Fixed Sleep Ratio}\label{subsec: opt_avgAoI_wrt_rates}

\begin{figure}
     \centering
     \subfigure[PAoI and sleep ratio with optimal PAoI and Improved TAoI-based policies under varying arrival rates. \label{fig:opt_avgAoI_wrt_rates_PAoI}]{\includegraphics[width=.9\linewidth]{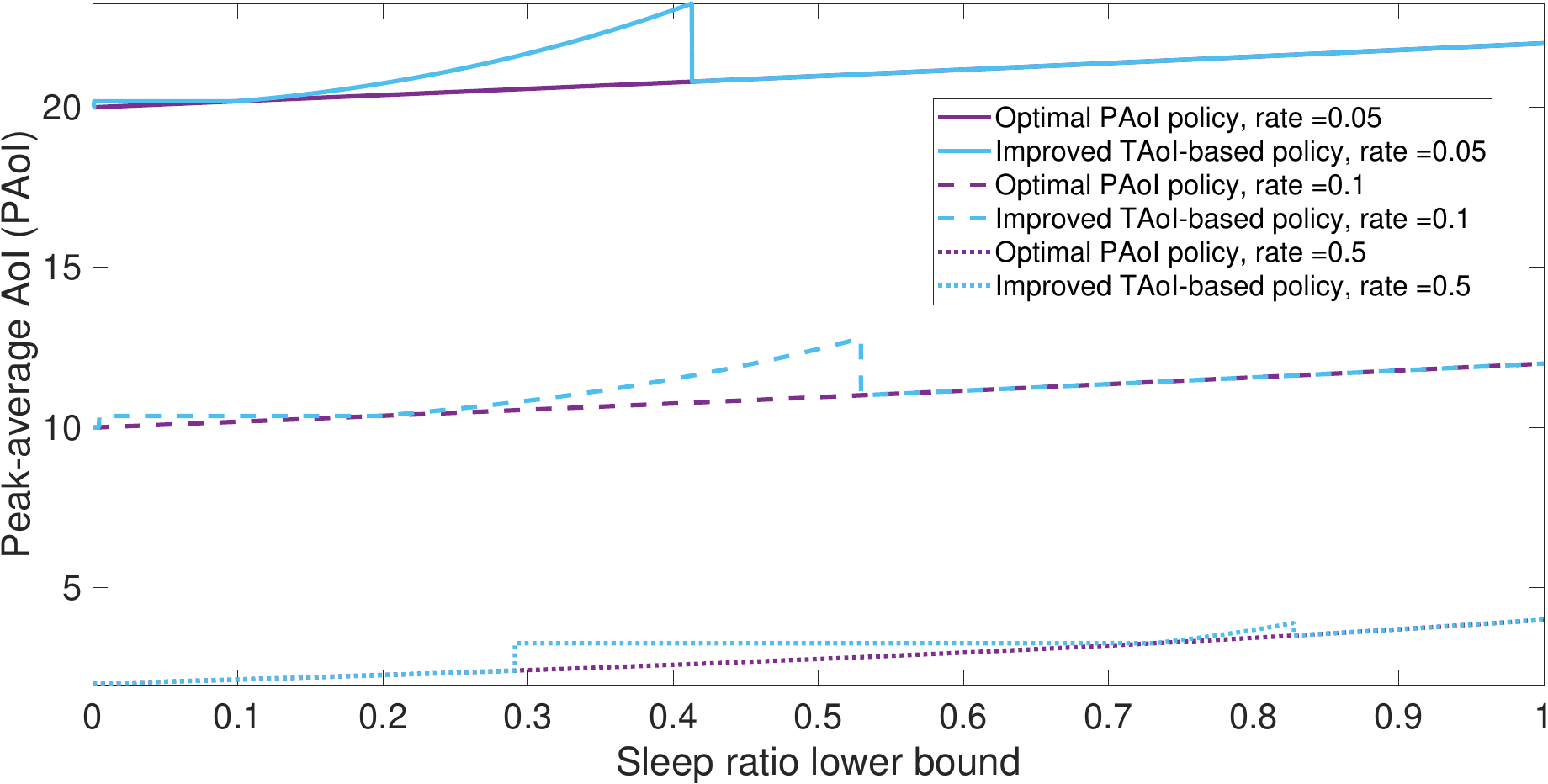}}
     \hfill
     \subfigure[TAoI and sleep ratio with optimal PAoI and Improved TAoI-based policies under varying arrival rates.\label{fig:opt_avgAoI_wrt_rates_TAoI}]{\includegraphics[width=.9\linewidth]{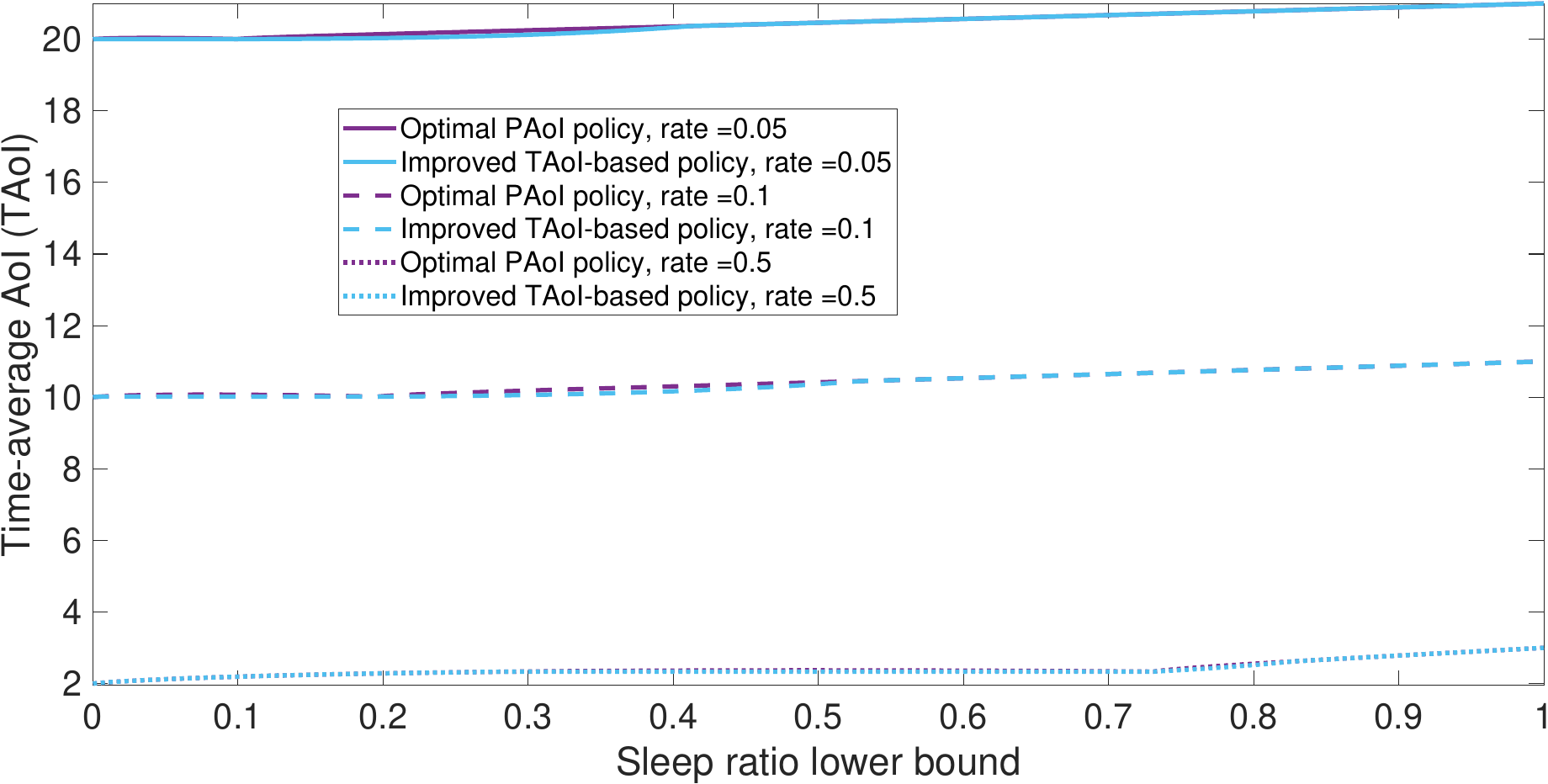}}
    \caption{Sleep ratio, PAoI, and TAoI with optimal PAoI and Improved TAoI-based policies under varying arrival rates.}
    \label{fig:opt_avgAoI_wrt_rates}
\end{figure}

{We examined how packet generation rates affect PAoI and TAoI while maintaining a fixed sleep ratio. In this analysis, the DRX parameters were adjusted according to the Optimal PAoI and Improved TAoI-based policies to keep the sleep ratio constant as the packet generation rate varied.}

{Our findings, illustrated in \cref{fig:opt_avgAoI_wrt_rates}, show that both PAoI and TAoI decrease with increasing packet generation rates. This is expected, as higher rates lead to more frequent updates. Importantly, {the Optimal PAoI policy consistently minimizes PAoI, while the improved TAoI-based policy effectively minimizes TAoI, demonstrating the robustness of both policies across rates.}}

{Additionally, as seen in \cref{subsec: sleepratio_thres_wrt_rates}, our simulations on the sleep ratio thresholds varying with arrival rates indicate a decreasing trend in sleep ratio thresholds as the arrival rates increase. This further supports the observed trends in \cref{fig:opt_avgAoI_wrt_rates}.}

{This analysis highlights the importance of appropriately adjusting DRX parameters to achieve optimal performance, reinforcing the correctness of our theoretical and simulation results.}

\subsection{Analysis with multiple conflicting UEs}\label{subsec:multiuser_DRX}

\begin{figure}
     \centering
     \subfigure[TAoI and PAoI across theoretical, simulated, and modified theoretical results as the number of devices varies with a fixed channel count of 2.\label{fig:taoi_paoi_vs_devices}]{\includegraphics[width=.9\linewidth]{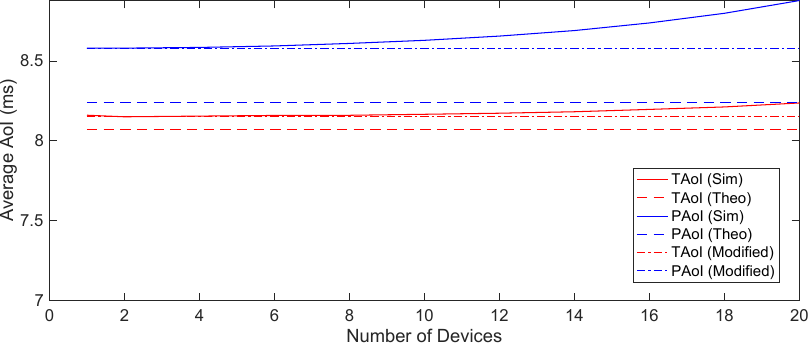}}
     \hfill
     \subfigure[TAoI and PAoI across theoretical, simulated, and modified theoretical results as the number of channels varies with a fixed device count of 20.\label{fig:taoi_paoi_vs_channels}]{\includegraphics[width=.9\linewidth]{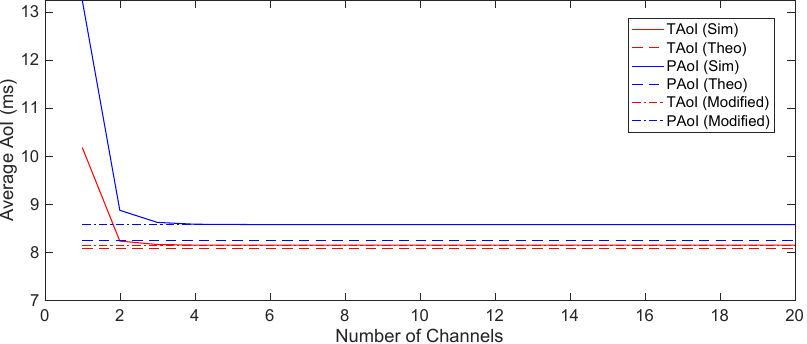}}
    \caption{TAoI and PAoI in multi-user DRX scenarios under varying device and channel configurations. $T_k = 0.5$ms, $T_o = 10$ms, $T_i = 5$ms and $T_s = 10$ms.}
    \label{fig:multiuser_DRX}
\end{figure}

{\cref{fig:taoi_paoi_vs_devices} and \cref{fig:taoi_paoi_vs_channels} compare the TAoI and PAoI across theoretical, simulated, and modified theoretical results under varying device and channel configurations, demonstrating the applicability of single-user DRX analysis in a multi-user scenario with multiple devices competing for limited channels.}

{The multi-user simulation incorporates a scheduling mechanism to address channel constraints. With $\xi$ available channels per transmission, the gNB schedules transmissions every $T_k$ ms, following a First-Come-First-Serve (FCFS) policy that prioritizes the oldest $\xi$ packets for active devices. This setup introduces a channel constraint, where packets may wait for available channels even if the device is ready for transmission. To capture the effects of channel constraints in the multi-user setting, we propose an additional theoretical analysis that incorporates these constraints by considering the delays introduced by scheduling, as discussed in Appendix \ref{apd:AoI_under_multiuser}.}

{In \cref{fig:taoi_paoi_vs_devices}, where the number of channels is fixed at 2 and the number of devices varies, both TAoI and PAoI increase as the device count rises. This result aligns with expectations since limited channel resources increase contention among devices, leading to delays in packet transmissions. Notably, these results indicate that theoretical predictions from the single-user analysis closely approximate the observed multi-user outcomes, validating the theoretical model for practical multi-user scenarios, and the modified theoretical prediction can correctly match the simulation results. Only when the number of devices largely exceeds the number of available channels do TAoI and PAoI metrics begin to deviate slightly from the modified theoretical predictions.}

{In \cref{fig:taoi_paoi_vs_channels}, where the number of devices is fixed at 20 and the number of channels varies, both TAoI and PAoI decrease with an increasing channel count. As channel availability grows, the gNB can simultaneously serve more devices, alleviating channel constraints and reducing the average age of received information. The case with a single available channel and 20 devices represents an extreme scenario, resulting in substantial deviation from the theoretical predictions. However, this situation is less concerning in practice, as the status update packets are typically small, meaning that such high contention is unlikely to pose a major issue in real systems.}

{Overall, these findings confirm that the theoretical results derived from single-user DRX analysis remain valid and closely approximate multi-user scenarios with moderate device counts. By incorporating channel constraints into the theoretical model, the modified analysis further improves accuracy, providing a robust framework for assessing DRX performance in environments with multiple conflicting UEs.}

\section{Conclusions}\label{sec:conclusion}
{In 6G networks, user experience is prioritized over traditional network performance metrics, with the AoI serving as a key indicator of the freshness of received information. However, there is a tradeoff between AoI and power saving when a UE is configured with DRX. In this study, we conducted a detailed examination of how DRX settings impact the freshness of data, as measured by AoI.} We meticulously developed analytical solutions for calculating the sleep ratio, peak-average AoI, and time-average AoI, introducing practical methods to fine-tune DRX parameters for optimal AoI outcomes within the constraints of a specified sleep ratio. Through Monte-Carlo simulation, we have not only confirmed the accuracy of our analytical models for PAoI and TAoI but also demonstrated their similarity in exhibiting consistent trends across varying DRX parameter adjustments.

{Our investigation reveals that implementing the optimal PAoI policy typically requires reducing DRX sleep time and adhering to minimum sleep ratio requirements. Conversely, our exploration into TAoI adjustments indicates that increasing DRX sleep time or maintaining a higher sleep ratio can be beneficial in specific scenarios. Interestingly, these two approaches may converge when the arrival rate is sufficiently high. Additionally, we note a crucial distinction between the goals of minimizing network delay and optimizing AoI in a status update system, highlighting their unique characteristics and objectives.}

\appendices

\section{Proof of \texorpdfstring{\cref{thm: Delta_T_non_convex}}{Theorem \ref{thm: Delta_T_non_convex}}}\label{apd: proof_of_Delta_T_non_convex}

If a function is convex, it should satisfy Jensen's inequality. That is, assume a function $f$ is convex with its domain $\dom(f)$. Let $x_1,x_2\in\dom(f)$ and $1 > \alpha > 0$. Then we have:
\begin{equation}\label{ieq: Jensen's_inequality}
    \alpha f(x_1) + (1-\alpha) f(x_2) \ge f(\alpha x_1 + (1-\alpha) x_2).
\end{equation}

The function $\Delta_T$, however, cannot satisfy the inequality. Since the closed-form solution of the function is complicated, we will give a counterexample using exact values. Let $x_1 = (\lambda_1, T_{o,1}, T_{i,1}, T_{s,1}) = (0.05, 0, 5, 2)$, $x_2 = (\lambda_2, T_{o,2}, T_{i,2}, T_{s,2}) = (0.05, 0, 15, 2)$ and $\alpha = 0.5$. According to the closed-form solution in \eqref{eq:closed_form_DeltaT}, we have $\Delta_T(x_1) = 20.9693$, $\Delta_T(x_2) = 20.8243$ and $\Delta_T(0.5(x_1+x_2)) = 20.9058$.
Since the above values do not satisfy Jensen's inequality \eqref{ieq: Jensen's_inequality}, we successfully find a counterexample and prove that the function $\Delta_T$ is non-convex.

Next, we will prove that the feasible region is also non-convex. Let $S$ be a vector space over the real numbers. The vectors are formulated as $(\lambda, T_o, T_i, T_s)$. A subset $C$ of $S$ is \textit{convex} if $\forall x_1,x_2 \in C$, $(1-t)x_1+tx_2$ belongs to $C$ and $t\in[0,1]$. We now assume $C$ is defined by \eqref{ieq:sleep_ratio_constraint} to \eqref{ieq:T_s_constraint}, and we will prove $C$ is non-convex by \cref{lem:feasible_region_nonconvex}.

\begin{lemma}\label{lem:feasible_region_nonconvex}
    Let $x_1 = (\lambda, T_{o,1}, T_{i,1}, T_{s,1})$, $x_2 = (\lambda, T_{o,2}, T_{i,2}, T_{s,2})$ belong to $C$. We assume $\gamma(x_1) = \gamma(x_2) = \Bar{\gamma}$ with $T_{s,1} < T_{s,2}$, $T_{o,1} < T_{o,2}, T_{o,2}\to\infty$ and $T_{i,1} = T_{i,2} = 0$. Then, for all points $x_c = t x_1 + (1-t) x_2, t\in(0,1)$, we have $\gamma(x_c) < \Bar{\gamma}$. Therefore, this contradicts to $\eqref{ieq:sleep_ratio_constraint}$ and thus $C$ is non-convex.
\end{lemma}
\begin{proof}
First, the assumption is valid because when we have $T_i = 0$ and a given $T_o$, the closed-form solution of $T_{s}$ exists by \eqref{eq:sleep_ratio}. According to the closed-form solution of sleep ratio in \eqref{eq:sleep_ratio} and the simplification of $T_i=0$, we define the new sleep ratio function $\gamma_{\text{new}}$ as shown below:
\begin{equation}
    \gamma_{\text{new}}(T_s, T_o) = \frac{\lambda T_s e^{\lambda T_s}}{\lambda T_s e^{\lambda T_s} + 1 - e^{-\lambda T_o}}.
\end{equation}

We also define points $x'_1 = (T_{s,1}, T_{o,1})$, $x'_2 = (T_{s,2}, T_{o,2})$, and $x_c = t x'_1 + (1-t) x'_2$ with $t \in (0, 1)$, we aim to prove that 
\begin{equation}
    \gamma_{\text{new}}(x_c) < \gamma_{\text{new}}(x'_2)
\end{equation}
under the condition $T_{s,1} < T_{s,2}$, $T_{o,1} < T_{o,2}$ and $ T_{o,2}\to\infty$.

First, we analyze the behavior of $\gamma_{\text{new}}(T_s, T_o)$ as $T_o \to \infty$. Since $\lim_{T_o \to \infty} e^{-\lambda T_o} = 0$, we have
\begin{equation}\label{eq:limited_revised_sleep_ratio}
    \lim_{T_o \to \infty} \gamma_{\text{new}}(T_s, T_o) = \frac{\lambda T_s e^{\lambda T_s}}{\lambda T_s e^{\lambda T_s} + 1}.
\end{equation}

For $x_c$, we have $T_{s,c} = t T_{s,1} + (1-t) T_{s,2}$ and $T_{o,c} = t T_{o,1} + (1-t) T_{o,2}$. Since $T_{o,2} \to \infty$ and $t \in (0, 1)$, it follows that $T_{o,c} \to \infty$. Therefore, both $x_c$ and $x_2$ have the sleep ratio following the result of \eqref{eq:limited_revised_sleep_ratio}. Moreover, the function $f(a) = \frac{a e^{a}}{a e^{a} + 1}$ is increasing for $a > 0$. Since $T_{s,1} < T_{s,2}$ and $t \in (0, 1)$, it follows that $T_{s,c} = t T_{s,1} + (1-t) T_{s,2} < T_{s,2}$. Therefore,
\begin{equation}
    \gamma_{\text{new}}(x_c) = \frac{\lambda T_{s,c} e^{\lambda T_{s,c}}}{\lambda T_{s,c} e^{\lambda T_{s,c}} + 1} < \gamma_{\text{new}}(x_2) = \gamma_{\text{new}}(x_1) = \Bar{\gamma}.
\end{equation}
\end{proof}

{\section{Average AoI with scheduled transmission.}\label{apd:AoI_under_multiuser}}

{In the multi-user scenario with channel constraints, packet transmissions are scheduled with a scheduling interval \( T_k \). To distinguish theoretical calculations in this context, we add a prime superscript. For simplicity, we assume \( T_k \) can be divided by \( T_o \), \( T_i \), and \( T_s \) exactly. Since the simulation results show that channel constraints have minimal impact in non-extreme scenarios, cases with packets persisting beyond one scheduling interval are excluded.}

{\subsection{Sleep ratio under a multi-user scenario \texorpdfstring{$\gamma^\prime$}{\textgamma'}.}
With the introduction of scheduling, the state transition probabilities remain unchanged. However, packets arriving in active states must wait for the next scheduled transmission to be sent. Thus, the expected sojourn time is calculated as a weighted average of the probabilities of being sent at each scheduling time, as shown below.}
{\begin{equation}
\begin{aligned}
    \mathbb{E}[W'_1] &= \sum_{i=1}^{T_o/T_k} i T_k \left(e^{-\lambda (i-1) T_k} - e^{-\lambda i T_k}\right) + T_o e^{-\lambda T_o}\\
\end{aligned}
\end{equation}}

{Similarly, we obtain the expected sojourn time for the Inactive state while the DRX sleep state's expected sojourn time remains unchanged:
\begin{equation}
\begin{aligned}
    \mathbb{E}[W'_2] &= \sum_{i=1}^{T_i/T_k} i T_k \left(e^{-\lambda (i-1) T_k} - e^{-\lambda i T_k}\right) + T_i e^{-\lambda T_i}, \mathbb{E}[W'_3] = T_s.
\end{aligned}
\end{equation}}

{With these modified sojourn times, we update the equilibrium probability \( \rho^{\prime}_i \) in state \( S_i \) based on \eqref{eq:equilibrium probability}, yielding the updated sleep ratio \( \gamma^{\prime} = \rho^{\prime}_3 \).}

{\subsection{PAoI under a multi-user scenario \texorpdfstring{$\Delta_P^\prime$}{\textDelta\_P\^'}.}
Since the packets in the gNB should wait until the next scheduled transmission, it is possible that there will be another packet arriving during the same scheduling interval, and thus, the previous packet will be discarded. The reason for packet loss and packet delay here is actually the same as during DRX sleep; only the duration changes from \( T_s \) to the scheduling interval \( T_k \). Therefore, we can directly use the results from \eqref{eq: prob_rec_pkt_in_state_3} and \eqref{eq: expected_rec_pkt_delay_in_state_3} to calculate the probability of successful packet reception and the expected delay of successfully received packets in the active states. Then, the updated effective arrival rate $\lambda_e^{\prime}$ and expected delay $\mathbb{E}[D^{\prime}]$ become
\begin{equation}\label{eq: prob_rec_pkt_in_state_1_2_multiuser}
\begin{aligned}
    \lambda_e^{\prime} = \lambda\left( \frac{(1 - \rho^{\prime}_3)(1-e^{-\lambda T_k})}{\lambda T_k} +  \frac{\rho^{\prime}_3(1-e^{-\lambda T_s})}{\lambda T_s} \right),
\end{aligned}
\end{equation}
\begin{align}
        \mathbb{E}[D^{\prime}] &= \frac{(1 - \rho^{\prime}_3) \left(\frac{1-e^{-\lambda T_k}}{\lambda T_k} - e^{-\lambda T_k}\right) + \rho^{\prime}_3 \left(\frac{1-e^{-\lambda T_s}}{\lambda T_s} - e^{-\lambda T_s}\right)}{\lambda_e^{\prime}},\label{eq:delay_result_original_form_multiuser}
\end{align}
and the PAoI under a multi-user scenario is $\Delta_P^{\prime} = \mathbb{E}[D^{\prime}] + \frac{1}{\lambda_e^{\prime}}$.}

{\subsection{TAoI under multi-user scenario \texorpdfstring{$\Delta_T^\prime$}{\textDelta\_T\^'}.}}
\begin{figure}
    \centering
    \includegraphics[width=\linewidth]{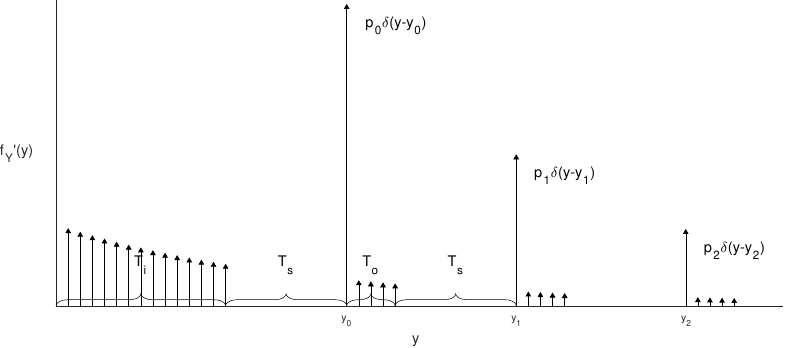}
    \caption{The probability density function of the inter-reception time under a multi-user scenario $Y^{\prime}$.  The interval between each delta function during active states is the scheduling interval $T_k$.}
    \label{fig:pdf_of_y_multiuser}
\end{figure}

{Similar to the expected sojourn time calculation, since packets are only received at each scheduling time, the continuous part of the inter-reception time's PDF is discretized to reflect the probability of reception at each scheduling time, as shown in \cref{fig:pdf_of_y_multiuser}. The updated second moment, $\mathbb{E}[{Y^{\prime}}^2]$, becomes
\begin{equation}
\begin{aligned}
    \mathbb{E}[{Y^{\prime}}^2] &= \sum_{i=1}^{T_i/T_k} (i T_k)^2\left(e^{-\lambda (i-1) T_k} - e^{-\lambda i T_k}\right) + \sum_{n=0}^{\infty} y_n^2 p_n\\
    &+ \sum_{n=0}^{\infty}\sum_{i=1}^{T_o/T_k} (y_n + i T_k)^2 \left(e^{-\lambda \left(y_n + (i-1) T_k\right)} - e^{-\lambda (y_n + i T_k)}\right),
\end{aligned}
\end{equation}
where the definitions of $y_n$ and $p_n$ follow \eqref{eq:def_of_yn} and \eqref{eq:def_of_pn}. Then, the final result of TAoI under a multi-user scenario can be presented as $\Delta_T^\prime = \frac{\lambda_e^{\prime}}{2} \mathbb{E}[{Y^{\prime}}^2] + \mathbb{E}[D^{\prime}]$.}

\bibliographystyle{IEEEtran}
\bibliography{references}

\begin{IEEEbiography}[{\includegraphics[width=1in,height=1.25in,clip,keepaspectratio]{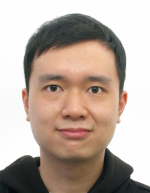}}]{Hung-Chun Lin} received his B.S. degree in electrical engineering and M.S. degree in communication engineering from National Taiwan University, Taipei, Taiwan, in 2021 and 2024. He is currently pursuing his Ph.D. degree in electrical and computer engineering at the Georgia Institute of Technology.

He received the Academic Excellence Award from the National Taiwan University in 2020. His research interests include wireless networks, information freshness, reinforcement learning and power-saving mechanisms. 
\end{IEEEbiography}

\begin{IEEEbiography}[{\includegraphics[width=1in,height=1.25in,clip,keepaspectratio]{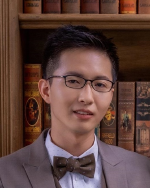}}]{Kuang-Hsun Lin} (Member, IEEE) obtained his B.S. degree in Electrical Engineering from National Taiwan University in 2015 and his Ph.D. degree in Communication Engineering from GICE at National Taiwan University in 2022. Since 2015, he has been working under the supervision of Prof. H.-Y. Wei at the Wireless and Mobile Networking Laboratory. He completed summer internships with MediaTek in 2015 and 2018. His research interests include wireless mobile networks, power-saving mechanisms for devices and networks, mobility management, and MAC protocol design. Currently, he is a Postdoctoral Researcher at GICE, National Taiwan University, and also serves as a Postdoctoral Research Assistant for Taiwan's NSTC 6G Program Office.
\end{IEEEbiography}

\begin{IEEEbiography}[{\includegraphics[width=1in,height=1.25in,clip,keepaspectratio]{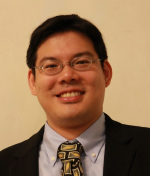}}]{Hung-Yu Wei} (Fellow, IEEE) is a Professor in the Department of Electrical Engineering and Graduate Institute of Communications Engineering (GICE), National Taiwan University (NTU). He is currently the Director of GICE and Chair of IoT Research Center at NTU. From 2019 to 2022, he served as the Interim Chair and Associate Chair of the Department of Electrical Engineering. He received his B.S. degree in electrical engineering from NTU in 1999, and his M.S. and Ph.D. degrees in electrical engineering from Columbia University in 2001 and 2005, respectively. He was a summer intern at Telcordia Applied Research in 2000 and 2001 and was with the NEC Labs America from 2003 to 2005. His research interests include next-generation wireless networks, IoT, and fog/edge computing.

He received the K.T. Li Distinguished Young Scholar Award from ACM Taipei/Taiwan Chapter in 2012, the Excellent Young Engineer Award from CIEE in 2014, the Wu Ta You Memorial Award from MOST in 2015, and the Outstanding Research Award from MOST in 2020. He has also been recognized with the NTU Excellent Teaching Award three times. He serves as Chair of IEEE 1935 working group for edge management and orchestration standard and Chair of IEEE 1934 Working Group for edge/fog computing and networking architecture standard. He is an Associate Editor for \textsc{IEEE IoT Journal} and \textit{IEEE IoT Magazine}. He is an IEEE Fellow.
\end{IEEEbiography}

\vfill

\end{document}